\documentclass[%
reprint,
superscriptaddress,
nofootinbib, % Rev8 marked proof: print editorial notes as page footnotes
 amsmath,amssymb,
 aps, 
 pra,
floatfix,
]{revtex4-2}

\usepackage{graphicx}% Include figure files

\usepackage{xcolor}

\usepackage{dcolumn}% Align table columns on decimal point
\usepackage{bm}% bold math
\usepackage{textcomp}% Upright micro prefix in units: \text{\textmu}.
\usepackage[colorlinks=true, allcolors=blue]{hyperref}
\begin{document}

\title{Analysis and control of valley state initialization error in silicon spin qubits}
\author{Chanung Park}
\affiliation{
NextQuantum Center, Department of Physics and Astronomy, and Institute of Applied Physics, Seoul National University, Seoul 08826, Korea
}
\author{Jaemin Park}%
\affiliation{
NextQuantum Center, Department of Physics and Astronomy, and Institute of Applied Physics, Seoul National University, Seoul 08826, Korea
}
\affiliation{Department of Physics and Astronomy, University of Rochester, Rochester, NY, 14627, USA}
\affiliation{University of Rochester Center for Coherence and Quantum Science, Rochester, NY, 14627, USA}
\author{Lucas E. A. Stehouwer}
\affiliation{
QuTech and Kavli Institute of Nanoscience, Delft University of Technology, PO Box 5046, 2600 GA Delft, The Netherlands
}
\author{Davide Degli Esposti}
\affiliation{
QuTech and Kavli Institute of Nanoscience, Delft University of Technology, PO Box 5046, 2600 GA Delft, The Netherlands
}
\author{Giordano Scappucci}
\affiliation{
QuTech and Kavli Institute of Nanoscience, Delft University of Technology, PO Box 5046, 2600 GA Delft, The Netherlands
}
\author{Dohun Kim}
\email{Contact author: dohunkim@snu.ac.kr}
\affiliation{
NextQuantum Center, Department of Physics and Astronomy, and Institute of Applied Physics, Seoul National University, Seoul 08826, Korea
}

\date{\today}% It is always \today, today,
%              but any date may be explicitly specified

% keywords{Suggested keywords}%Use showkeys class option if keyword

\begin{abstract}
We study valley state initialization errors in a gate-defined $^{28}\mathrm{Si}/\mathrm{SiGe}$ double quantum dot.
Silicon quantum dots possess a low-energy valley degree of freedom in addition to spin.
During Pauli spin blockade (PSB) initialization, charge separation can populate unintended valley branches.
We call this process valley leakage and the resulting unintended population the valley leakage population.
Experimentally, frequency-resolved Rabi measurements show that the extracted valley leakage population can increase, decrease, or vary nonmonotonically with ramp time and is generally lower in the gate configuration that places the qubit pair farther from the charge sensor.
We describe the initialization dynamics with a five-state singlet charge-valley model that includes coherent evolution, finite-temperature phonon transitions, and sensor-induced fluctuations of the local valley coupling.
Within the minimal phase-only tunneling model, the relative valley phase organizes the calculated ramp-time regimes, while sensor-induced perturbations modify the leakage population in a phase- and ramp-dependent manner.
The model further predicts that the sensor operating point can affect the initialized valley population.
Consistent with this prediction, a sensor-plunger-voltage sweep reveals a nonmonotonic dependence of the extracted leakage population on the sensor operating point.
Together, these results highlight the role of both the local valley structure and the sensor environment in valley-sensitive initialization.
\end{abstract}

\maketitle

\section{\label{sec:intro}Introduction}

Electron spins confined in semiconductor quantum dots offer a promising platform for quantum information processing, combining long spin coherence with compatibility with semiconductor fabrication~\cite{Loss1998, Hanson2007, Burkard2023}.
Silicon is particularly attractive because its established materials and fabrication technologies offer a route toward reproducible and scalable gate-defined quantum-dot devices~\cite{Zwanenburg2013, Steinacker2025Foundry, GonzalezZalba2021}.
Silicon spin qubit experiments have progressed from coherent spin control~\cite{Maune2012, Kawakami2014} and two-qubit gates~\cite{Veldhorst2015TwoQubit} to high-fidelity logic gates~\cite{Yoneda2018, Noiri2022, Xue2022, Mills2022}.
Recent advances include multi-qubit and encoded processors~\cite{Philips2022, Weinstein2023}, as well as coherent spin shuttling to transport quantum information between spatially separated qubits~\cite{Struck2024, DeSmet2025, Undseth2026ParityChecks}.
Industry-compatible devices and integrated cryogenic electronics provide further steps toward scalable control~\cite{Steinacker2025Foundry, HRL2026DigitalQPU}.

Spin initialization and readout in gate-defined quantum dots commonly use spin-to-charge conversion through energy-selective tunneling (EST) to a reservoir or Pauli spin blockade (PSB) between neighboring dots~\cite{Elzerman2004, Takeda2024Parity}.
In EST, the Zeeman-split dot levels are aligned with the reservoir Fermi level so that only one spin state can tunnel.
This gives a single-electron charge signal without requiring a second quantum dot.
However, EST requires reservoir access and sufficient readout time to detect stochastic tunneling.
Spin selectivity is also reduced when thermal broadening in the reservoir becomes comparable to the Zeeman splitting~\cite{Elzerman2004, Jansen2024HighTemp}.
By contrast, PSB uses spin-dependent interdot tunneling to produce distinct charge outcomes~\cite{Ono2002, Petta2005, Fogarty2018IntegratedSilicon}.
Within the blockade window, a singlet can tunnel to the accessible charge configuration while a triplet remains blocked.
Unlike EST, PSB does not require direct exchange with a reservoir during readout and can provide spin-to-charge conversion on a more deterministic timescale.
Its readout window can be set by singlet-triplet, valley, or orbital energy splittings rather than solely by the Zeeman splitting~
\cite{Fogarty2018IntegratedSilicon, Takeda2024Parity}.
These features have made PSB a widely used method for initialization and readout across silicon quantum-dot qubit architectures~\cite{Fogarty2018IntegratedSilicon, Philips2022, Weinstein2023, Huang2024Algorithmic, Takeda2024Parity, HRL2026DigitalQPU}.

In silicon, interdot charge transfer must also account for a low-energy valley degree of freedom.
Strain raises four of the six bulk conduction-band valleys, leaving two low-energy valleys whose residual degeneracy is lifted by confinement and the interface structure~\cite{Friesen2007, Saraiva2009, Friesen2010, Culcer2010Multivalley}.
The resulting valley splitting and local valley states depend on interface structure, electric field, dot position, and alloy disorder, and can vary across a device~\cite{Yang2013, Hollmann2020, PaqueletWuetz2022, Losert2023, Marcks2025, Thayil2025, Salamone2026TwoBand}.
A large valley splitting energetically separates the excited valley states, but transfer through a changing local valley structure can still populate unintended branches.
This issue is relevant to spin shuttling, where an electron samples the valley landscape along its path~\cite{Struck2024, Volmer2024, Volmer2026}.
PSB initialization also involves interdot transfer, so the local valley structure can affect the state prepared before spin manipulation~\cite{Culcer2010Multivalley, Cywinski2026}.

Efforts to address valley-related errors have followed both materials engineering and control approaches.
Materials studies investigate valley-splitting variability and explore quantum-well, interface, and alloy engineering to increase the splitting and improve its reproducibility~\cite{PaqueletWuetz2022, Losert2023, McJunkin2022WiggleWell, DegliEsposti2024, Marcks2025, Thayil2026Optimization}.
Control studies characterize the local valley landscape and optimize confinement or transport trajectories to suppress valley excitation~\cite{Volmer2024, Losert2024Strategies, Nemeth2025, Oda2026ValleySuppression, Volmer2026}.
Theory has shown that the local valley structure can affect PSB spin-to-charge conversion~\cite{Tagliaferri2018} and that charge separation from $(4,0)$ to $(3,1)$ can populate multiple valley configurations~\cite{Cywinski2026}.
Because PSB readout typically relies on a nearby charge sensor, sensor backaction must also be considered.
Charge-detector backaction has been observed in quantum-dot systems~\cite{Haldar2025ChargeSensorBackaction}, and experiments on silicon spin qubits have identified sensor-induced noise that depends on the sensor operating point~\cite{Park2025PassiveSuppression}.
How such sensor backaction affects the valley population prepared during PSB initialization remains largely unexplored.

Here we investigate valley state initialization errors during PSB-based initialization in a gate-defined $^{28}\mathrm{Si}/\mathrm{SiGe}$ double quantum dot.
The initialization sequence begins from an accepted $(4,0)$ state and proceeds through charge separation into $(3,1)$ followed by a wait before spin manipulation.
During this process, transfer into unintended valley branches is referred to as \emph{valley leakage}, and the resulting unintended population in a given dot defines its \emph{valley leakage population}.
We characterize this population using frequency-resolved Rabi measurements and model the initialization dynamics with a multivalley open-system description that incorporates the local valley structure, finite-temperature phonon transitions, and sensor-induced fluctuations.
Together, the measurements and model provide a framework for understanding how valley leakage emerges from the interplay of charge-separation dynamics, local valley structure, and the sensor environment.

\section{\label{sec:experiment}Experimental signature of valley leakage}

\begin{figure*}[t]
    \centering
    \includegraphics[width=17.5cm]{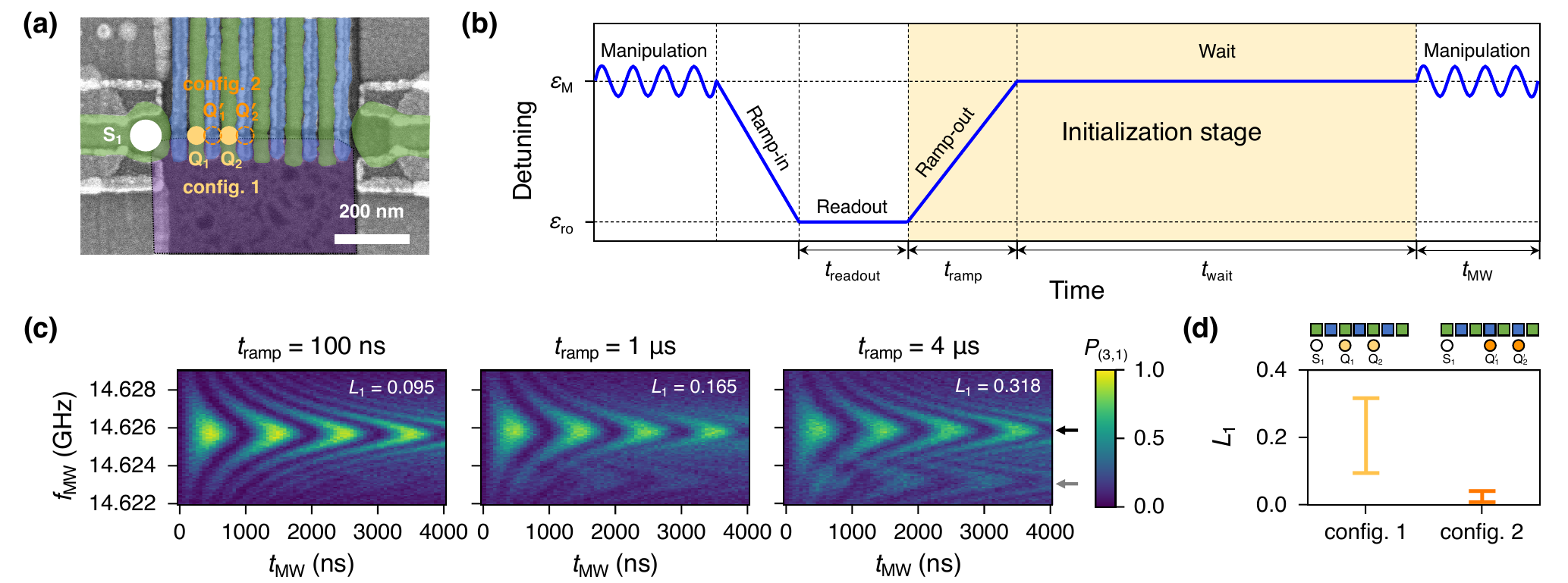}
    \caption{
    \textbf{Experimental signature of valley leakage.}
    (a) False-colored scanning electron micrograph of the gate-defined $^{28}\mathrm{Si}/\mathrm{SiGe}$ device.
    Purple marks the screening gate.
    Blue and green mark gates used as barriers and plungers, respectively, in configuration 1.
    A white circle marks charge sensor $S_1$.
    Yellow filled circles mark $Q_1$ and $Q_2$ in configuration 1. Orange open circles with dashed outlines mark the corresponding positions $Q_1'$ and $Q_2'$ in configuration 2.
    Configuration 2 interchanges the roles of the plunger and barrier gates, placing both qubit dots farther from $S_1$~\cite{Park2026HighlyTunable}.
    (b) Pulse sequence used to prepare and probe the valley population.
    The interdot detuning $\varepsilon$ controls the relative energy of the $(4,0)$ and $(3,1)$ charge configurations.
    For Pauli spin blockade (PSB) readout, $\varepsilon$ is ramped from $\varepsilon_{\mathrm{M}}$ to $\varepsilon_{\mathrm{ro}}$.
    The readout duration is denoted by $t_{\mathrm{readout}}$.
    After an accepted $(4,0)$ outcome, the pale-yellow initialization stage consists of a ramp back to $\varepsilon_{\mathrm{M}}$ over $t_{\mathrm{ramp}}$, followed by a wait of duration $t_{\mathrm{wait}}$.
    A microwave pulse of duration $t_{\mathrm{MW}}$ follows.
    (c) Frequency-resolved Rabi (``Rabi-chevron'') maps of $Q_1$ in configuration 1 for $t_{\mathrm{ramp}}=100~\mathrm{ns}$, $1~\text{\textmu}\mathrm{s}$, and $4~\text{\textmu}\mathrm{s}$, from left to right.
    The maps show the probability $P_{(3,1)}$ of obtaining the $(3,1)$ outcome after PSB readout as a function of microwave frequency $f_{\mathrm{MW}}$ and pulse duration $t_{\mathrm{MW}}$.
    The black and gray arrows in the rightmost map mark the dominant and weaker resonances, respectively. The three maps share the color scale shown at the right.
    The panel labels give estimates of the $Q_1$ valley leakage population $L_1$ obtained from the two-resonance fit described in Appendix~\ref{app:measurement}.
    (d) Comparison of the $Q_1$ valley leakage population $L_1$ between configurations 1 (yellow) and 2 (orange).
    The schematics above the plot show the relative positions of charge sensor $S_1$ and the two qubit dots in each configuration.
    The vertical bars span the minimum and maximum $L_1$ values extracted from the available measurements in each configuration.
    }
    \label{fig:rabi_chevron}
\end{figure*}

\subsection{\label{subsec:device_protocol}Device and pulse protocol}

Figure~\ref{fig:rabi_chevron}(a) shows the gate-defined $^{28}\mathrm{Si}/\mathrm{SiGe}$ double quantum dot and nearby charge sensor $S_1$ used in this work.
The sensor is operated by radio-frequency (rf) reflectometry~\cite{Liu2021RFReflectometry}.
The sensor distinguishes the $(4,0)$ and $(3,1)$ charge configurations during PSB readout.
Gate pulses are applied in a calibrated virtual-gate basis, with the interdot detuning $\varepsilon$ serving as the main control coordinate for the relative energy of the two charge configurations.
Further details of the device, virtual-gate calibration, and rf-reflectometry setup are given in Appendix~\ref{app:setup}.

The pulse sequence is shown in Fig.~\ref{fig:rabi_chevron}(b).
After an accepted $(4,0)$ readout outcome, the detuning is ramped from $\varepsilon_{\mathrm{ro}}$ to $\varepsilon_{\mathrm{M}}$ over $t_{\mathrm{ramp}}$, separating the charge into $(3,1)$.
After a wait of duration $t_{\mathrm{wait}}$, a microwave pulse of duration $t_{\mathrm{MW}}$ drives the spin, after which PSB readout is performed.
The ramp and wait together form the initialization stage considered here.

We use two gate configurations in the same device to vary the qubit-sensor separation~\cite{Park2026HighlyTunable}.
Within each configuration, $Q_1$ denotes the qubit dot closer to $S_1$.
Primes in Fig.~\ref{fig:rabi_chevron}(a,d) label the corresponding positions in configuration 2.
Configuration 1 uses the conventional gate assignment and is used for most measurements.
Configuration 2 is obtained by interchanging the plunger- and barrier-gate roles, shifting both qubit dots farther from $S_1$.
This reconfiguration provides a comparison of the $Q_1$ leakage population at two qubit-sensor separations.

\subsection{\label{subsec:rabi_chevron}Rabi-chevron measurements of the leakage population}

We probe $Q_1$ by sweeping the microwave frequency around its spin resonance and varying the pulse duration. We denote the probability of the $(3,1)$ outcome after PSB readout by $P_{(3,1)}$.
Figure~\ref{fig:rabi_chevron}(c) shows representative Rabi-chevron maps for three initialization ramp times in configuration 1.
Each map contains a dominant chevron and a weaker response at a nearby resonance frequency, indicated by black and gray arrows, respectively, in the rightmost map of Fig.~\ref{fig:rabi_chevron}(c).
Different valley branches of a silicon quantum dot can have slightly different effective electron $g$ factors and therefore different spin-resonance frequencies~\cite{Ferdous2018, Ruskov2018, Woods2024GFactor}.
A nearby resonance could in principle also arise from residual exchange.
However, exchange spectroscopy performed under the same tuning conditions places an upper bound of order $10~\mathrm{kHz}$ on the residual exchange coupling, far below the observed separation between the two Rabi resonances.
Residual exchange is therefore too weak to account for the double-resonance structure.
Together with the known valley dependence of the effective electron $g$ factor, this supports our interpretation of the two resonances as spin rotations in different valley branches of $Q_1$.
Under this assignment, the dominant and weaker responses, with fitted amplitudes $A_1$ and $A_2$, correspond to the intended and unintended branches, respectively. Their relative amplitudes define the operational $Q_1$ valley leakage estimator $L_1$.
The fitting procedure and the assumptions underlying this interpretation are described in Appendix~\ref{app:measurement}.

The Rabi-chevron measurement alone does not determine when the unintended branch becomes populated.
For the maps analyzed here, the fitted sum $A_1+A_2$ remains close to unity, indicating that the two resolved spin resonances account for most of the fitted response.
We therefore treat the microwave pulse primarily as a probe of the valley population, assuming that intervalley transfer and additional spin-parity-changing processes during the pulse are negligible.
We further assume that singlet states associated with either resonance return to the same $(4,0)$ outcome during PSB readout, so the readout does not distinguish the valley branches through separate charge channels.
Because each accepted cycle begins from a confirmed $(4,0)$ state before charge separation, these assumptions allow us to associate the extracted $L_1$ with leakage generated during the subsequent initialization stage.

For the tuning in Fig.~\ref{fig:rabi_chevron}(c), $L_1$ increases with ramp time.
This trend differs from the monotonic suppression of diabatic transfer expected for slower passage through an isolated, noiseless avoided crossing.
Across other tunings, $L_1$ can increase, decrease, or vary nonmonotonically with ramp time.

We next compare the $Q_1$ leakage population between the two gate configurations.
Figure~\ref{fig:rabi_chevron}(d) shows the minimum and maximum $L_1$ values extracted from the available experimental data sets in each configuration.
In configuration 2, $Q_1$ is farther from the charge sensor $S_1$ than in configuration 1, providing an empirical comparison at two qubit-sensor separations.
The extracted $L_1$ values generally occupy a lower range in configuration 2.
Together, the ramp-time and qubit-sensor separation trends indicate that ramp adiabaticity alone is insufficient to describe the leakage.
These observations motivate a model that combines multivalley charge transfer, dissipation, and sensor-induced perturbations.

\section{\label{sec:model}The model}

To interpret the ramp-time and qubit-sensor separation trends observed in Sec.~\ref{sec:experiment}, we use a multivalley open-system model of the initialization stage.
The model follows the system from charge separation across the $(4,0)$--$(3,1)$ transition through the subsequent wait before the microwave pulse.
During this evolution, we include coherent dynamics within the singlet sector together with finite-temperature phonon transitions and sensor-induced fluctuations of the local valley coupling.
Our aim is to identify mechanisms consistent with the observations rather than to extract microscopic parameters for each experimental tuning.
The connection between the calculated valley populations and the measured Rabi response is discussed in Appendix~\ref{app:measurement}.

\subsection{\label{subsec:valley_coupling}Valley coupling in a double quantum dot}

For qubit dot $Q_i$, we parameterize the local intervalley coupling as
\begin{equation}
    \Delta_i
    =
    \frac{E_{vi}}{2}e^{i\phi_i},
    \label{eq:valley_splitting_phase_model}
\end{equation}
where $E_{vi}$ is the local valley splitting and $\phi_i$ is the valley phase defining the local valley eigenbasis~\cite{Saraiva2009, Friesen2010, Culcer2010, Saraiva2011}.
Both $E_{vi}$ and $\phi_i$ can vary with confinement and dot position in the disordered Si/SiGe environment~\cite{Culcer2010, PaqueletWuetz2022}.
The microscopic intervalley coupling and the associated disorder statistics are summarized in Appendix~\ref{app:valley_theory}.

Although the absolute valley phase of an isolated dot can be absorbed into its local basis, the phase difference between two coupled dots remains in the interdot tunnel matrix elements.
We define the relative valley phase as
\begin{equation}
    \Delta\phi_v
    =
    \phi_2-\phi_1.
    \label{eq:relative_phase_model}
\end{equation}
Assuming that bare interdot tunneling does not mix the two conduction-band valleys along the growth direction, projection onto the local valley eigenstates yields, after absorbing gauge-dependent phases,
\begin{equation}
    t_{\mathrm{intra}}
    =
    t_c\cos\left(\frac{\Delta\phi_v}{2}\right),
    \quad
    t_{\mathrm{inter}}
    =
    t_c\sin\left(\frac{\Delta\phi_v}{2}\right).
    \label{eq:t_intra_inter_model}
\end{equation}
Here, $t_c$ is the bare valley-conserving tunnel amplitude, and $t_{\mathrm{intra}}$ and $t_{\mathrm{inter}}$ denote tunneling that preserves or changes the local valley eigenstate, respectively.
The relative valley phase $\Delta\phi_v$ therefore controls how the tunnel coupling is distributed among the valley-resolved transfer pathways within this approximation~\cite{Culcer2010, Tagliaferri2018, Borjans2021IntervalleyTunnel}.

An additional direct interdot-intervalley matrix element can modify these tunnel couplings beyond the phase-only relations~\cite{King2026ValleyCouplings}.
We omit this independent term from the minimal model because its magnitude and phase are not constrained by the present measurements.
Consequently, the interpretation of $\Delta\phi_v$ and the locations of the calculated regimes are specific to the phase-only tunneling approximation.

\subsection{\label{subsec:charge_separation_hamiltonian}Hamiltonian for multivalley charge separation}

We model the $(4,0)$--$(3,1)$ transition within the singlet sector.
The scope and limitations of this singlet-sector approximation are discussed in Appendix~\ref{app:triplet_leakage}.
We take the accepted $(4,0)$ state to be the singlet $|S_0\rangle$.
The separated $(3,1)$ sector contains four singlets $|S_{\mu\nu}\rangle$, where $\mu,\nu=g,e$ label the local valley states of the unpaired electrons in $Q_1$ and $Q_2$, with $g$ and $e$ denoting the ground and excited valley states, respectively.
With the three-electron shell filling of $Q_1$, the intended lowest $(3,1)$ singlet is $|S_{eg}\rangle$~\cite{Cywinski2026}.
The other three states describe alternative valley occupations.
We use the ordered basis
\begin{equation}
    \mathcal{B}
    =
    \{
    |S_0\rangle,
    |S_{eg}\rangle,
    |S_{gg}\rangle,
    |S_{ee}\rangle,
    |S_{ge}\rangle
    \}.
    \label{eq:singlet_basis_model}
\end{equation}
Taking the energy of $|S_{eg}\rangle$ as zero, the reference Hamiltonian is
\begin{equation}
    \resizebox{0.98\columnwidth}{!}{$\displaystyle
    H_0(t)
    =
    \begin{pmatrix}
    \varepsilon(t) & -\sqrt{2}t_{\mathrm{inter}} & -\sqrt{2}t_{\mathrm{intra}} & -\sqrt{2}t_{\mathrm{intra}} & -\sqrt{2}t_{\mathrm{inter}} \\
    -\sqrt{2}t_{\mathrm{inter}} & 0 & 0 & 0 & 0 \\
    -\sqrt{2}t_{\mathrm{intra}} & 0 & E_{v1} & 0 & 0 \\
    -\sqrt{2}t_{\mathrm{intra}} & 0 & 0 & E_{v2} & 0 \\
    -\sqrt{2}t_{\mathrm{inter}} & 0 & 0 & 0 & E_{v1}+E_{v2}
    \end{pmatrix}.
    $}
    \label{eq:five_level_hamiltonian_model}
\end{equation}
Here, $\varepsilon(t)$ is the time-dependent detuning between the $(4,0)$ state $|S_0\rangle$ and the reference $(3,1)$ state $|S_{eg}\rangle$.
The $\sqrt{2}$ factor is the singlet enhancement of the charge-transition matrix element.

\subsection{\label{subsec:detuning_ramp}Initialization sequence and valley leakage population}

We now apply the model to the initialization sequence used in the experiment.
The simulation begins from the accepted $(4,0)$ state, after which the detuning is ramped linearly from $\varepsilon_{\mathrm{ro}}$ to $\varepsilon_{\mathrm{M}}$ over $t_{\mathrm{ramp}}$.
To match the experimental sequence, the system is then held at $\varepsilon_{\mathrm{M}}$ for $t_{\mathrm{wait}}=100~\text{\textmu}\mathrm{s}$ before microwave manipulation.
The coherent, sensor-induced, and phonon-assisted dynamics remain active during this wait.
We therefore evaluate the density matrix $\rho(t_f)$ immediately before the microwave pulse, at $t_f = t_\mathrm{ramp} + t_\mathrm{wait}$.
To characterize the valley population prepared by this sequence, we define
$\Pi_{\mu\nu}=|S_{\mu\nu}\rangle\langle S_{\mu\nu}|$.
The projector onto the separated $(3,1)$ sector and its population are
\begin{equation}
    \Pi_{31}=\Pi_{eg}+\Pi_{gg}+\Pi_{ee}+\Pi_{ge},
    \quad
    p_{31}=\mathrm{Tr}[\Pi_{31}\rho(t_f)].
    \label{eq:separated_population_model}
\end{equation}
For $p_{31}>0$, the valley leakage populations of $Q_1$ and $Q_2$, conditioned on the occupation of the $(3,1)$ sector, are
\begin{equation}
    \begin{aligned}
    L_1&=
    \frac{\mathrm{Tr}[(\Pi_{gg}+\Pi_{ge})\rho(t_f)]}{p_{31}},\\
    L_2&=
    \frac{\mathrm{Tr}[(\Pi_{ee}+\Pi_{ge})\rho(t_f)]}{p_{31}}.
    \end{aligned}
    \label{eq:dot_resolved_leakage_model}
\end{equation}
Here, $L_1$ and $L_2$ denote the valley leakage populations of $Q_1$ and $Q_2$, respectively.
In this work, we focus on $L_1$ for comparison with the experimentally extracted $Q_1$ leakage population.
Both quantities are conditional populations within the separated $(3,1)$ sector and therefore should not be interpreted as the total initialization infidelity.

\subsection{\label{subsec:sensor_fluctuation}Sensor-induced valley fluctuations}

Motivated by the observed dependence of $L_1$ on the qubit-sensor separation, we include the effect of charge fluctuations in the nearby charge sensor.
We model the sensor as a classical two-state fluctuator~\cite{Paladino2014Noise} that switches between sensor states $-$ and $+$, which differ by one electron.

Sensor charge fluctuations can perturb the electrostatic environment of nearby quantum dots~\cite{Haldar2025ChargeSensorBackaction, Park2025PassiveSuppression}.
The local valley coupling depends on confinement and dot position~\cite{Culcer2010, Losert2023}, so we represent this backaction as fluctuations in its magnitude and phase.
We write the sensor-induced change on dot $Q_i$ as
\begin{equation}
    \delta\Delta_i
    =
    (\delta E_{vi}/2+i\delta v_i)e^{i\phi_i},
    \label{eq:delta_sensor_model}
\end{equation}
where $\delta E_{vi}$ gives the first-order change in valley splitting and $\delta v_i$ mixes the local valley eigenstates in the reference basis.
For the calculations presented here, we set $\delta\Delta_2=0$ as a minimal approximation motivated by the weaker sensor coupling expected for the more distant dot $Q_2$.
The corresponding electrostatic estimate of this spatial asymmetry is given in Appendix~\ref{app:sensor_displacement_estimate}, while the resulting five-level perturbation is constructed explicitly in Appendix~\ref{app:sensor_fluctuator}.

Because the two sensor charge configurations produce different electrostatic environments, the qubit dynamics are governed by a Hamiltonian conditioned on the instantaneous sensor state.
Taking the $-$ configuration as the reference, we write
\begin{equation}
    H_-(t)=H_0(t),
    \quad
    H_+(t)=H_0(t)+\delta H_{S1}.
    \label{eq:Hs_model}
\end{equation}
Here $\delta H_{S1}$ is the five-level perturbation generated by the sensor-induced changes $\delta\Delta_i$ introduced above.

To describe stochastic switching between these two configurations, we use a stochastic-Liouville approach~\cite{Kubo1963SLE}.
We evolve subnormalized sensor-conditioned density matrices $\rho_-$ and $\rho_+$, whose traces give the sensor-state probabilities. Their sum is the physical density matrix,
\begin{equation}
    \rho(t)=\rho_+(t)+\rho_-(t).
    \label{eq:rho_reconstruct_model}
\end{equation}
The coupled equations are
\begin{equation}
    \begin{aligned}
    \dot{\rho}_\pm
    =&
    -\frac{i}{\hbar}[H_\pm(t),\rho_\pm]
    +\mathcal{L}_{\mathrm{ph}}^{(\pm)}[\rho_\pm]\\
    &-\frac{1}{2}\{W_{\pm\to\mp},\rho_\pm\}
    +\sqrt{W_{\mp\to\pm}} \rho_\mp \sqrt{W_{\mp\to\pm}}.
    \end{aligned}
    \label{eq:conditional_master_model}
\end{equation}
The superoperator $\mathcal{L}_{\mathrm{ph}}^{(\pm)}$ describes phonon-assisted transitions for sensor state $\pm$ and is defined in Sec.~\ref{subsec:thermal_transition}.
$W_{\pm\to\mp}$ are nonnegative diagonal switching-rate matrices in the localized charge-valley basis.
Their diagonal form describes a charge-sensitive sensor that distinguishes the $(4,0)$ and $(3,1)$ sectors without resolving valley labels within a given charge sector.
The square-root gain terms define a phenomenological completely positive jump model.
Its joint-state representation and limitations are discussed in Appendix~\ref{app:sensor_fluctuator}.

Because the $(4,0)$ and $(3,1)$ charge configurations shift the sensor level differently, the sensor switching rates depend on the instantaneous double-dot charge sector.
For a sensor plunger voltage $V_{S1}$, the switching rates in the linear-response, constant-$\Gamma$ approximation are
\begin{equation}
\begin{split}
    W_{-\to+}^{(q)}(V_{S1})&=\Gamma f(\alpha_S V_q^{\mathrm{loc}},T),\\
    W_{+\to-}^{(q)}(V_{S1})&=\Gamma[1-f(\alpha_S V_q^{\mathrm{loc}},T)],
    \label{eq:sensor_switching_rates_main}
\end{split}
\end{equation}
where $q\in\{(4,0),(3,1)\}$ labels the double-dot charge sector and $f(E, T) = [1 + \exp(E/k_B T)]^{-1}$ is the Fermi function at temperature $T$.
Here, $\Gamma=W_{-\to+}^{(q)}+W_{+\to-}^{(q)}$ is the fixed total switching rate, $\alpha_S$ is the sensor lever arm, and $V_q^{\mathrm{loc}}$ is the local voltage detuning from the selected Coulomb peak, including the shift due to the double-dot charge sector $q$.
At each sensor voltage, we select the sensor-state transition corresponding to the nearest Coulomb peak. The same pair of sensor states is used for both double-dot charge sectors, as described in Appendix~\ref{app:sensor_fluctuator}.
The rates $W_{-\to+}^{(q)}$ and $W_{+\to-}^{(q)}$ describe electron loading and unloading of the sensor, respectively.
Changing the sensor operating point modifies both rates and hence the relative occupations of the two sensor configurations.
Their charge-sector dependence is retained throughout the initialization sequence.
We initialize the qubit in $|S_0\rangle$ and the sensor with the stationary probabilities $p_\pm^{(4,0)}$ of the $(4,0)$ sector.
The initial condition density matrices are therefore $\rho_\pm (0) = p_\pm^{(4,0)}|S_0\rangle\langle S_0|$, with $p_\pm^{(4,0)}$ defined in Appendix~\ref{app:sensor_stationary_interpretation}.

\subsection{\label{subsec:thermal_transition}Finite-temperature transitions between valley branches}

We also include phonon-assisted transitions between the instantaneous eigenstates of $H_\pm(t)$.
These processes act during both the ramp and the subsequent wait and can redistribute population after the valley-resolved anticrossings are traversed.
Using instantaneous states $|n_\pm(t)\rangle$ with energies $E_{n,\pm}(t)$ and jump operators $J_{mn}^{(\pm)}=|m_\pm (t) \rangle\langle n_\pm (t)|$, we write
\begin{equation}
    \begin{aligned}
    \mathcal{L}_{\mathrm{ph}}^{(\pm)}[\rho_\pm]
    =&\sum_{m\ne n}\Gamma_{n\rightarrow m}^{(\pm)}
    \Bigl[J_{mn}^{(\pm)}\rho_\pm J_{mn}^{(\pm)\dagger}\\
    &-\frac{1}{2}\{J_{mn}^{(\pm)\dagger}J_{mn}^{(\pm)},\rho_\pm\}\Bigr].
    \end{aligned}
    \label{eq:phonon_lindblad_model}
\end{equation}
For $E_{n,\pm}>E_{m,\pm}$, emission and absorption obey detailed balance,
\begin{equation}
\begin{split}
    \Gamma_{n\rightarrow m}^{(\pm)}&=\Gamma_{nm}^{(0,\pm)}[n_B(\omega_{nm}^{(\pm)})+1],\\
    \Gamma_{m\rightarrow n}^{(\pm)}&=\Gamma_{nm}^{(0,\pm)}n_B(\omega_{nm}^{(\pm)}),
    \label{eq:finite_temperature_rates_main}
\end{split}
\end{equation}
where $\Gamma_{nm}^{(0,\pm)}$ is the zero-temperature relaxation rate from state $n$ to state $m$, $\hbar\omega_{nm}^{(\pm)}=E_{n,\pm}-E_{m,\pm}$, and $n_B(\omega)=[\exp(\hbar\omega/k_BT)-1]^{-1}$ is the Bose--Einstein distribution.
The deformation-potential rates and Gaussian-envelope approximation used to evaluate $\Gamma_{nm}^{(0,\pm)}$ are specified in Appendix~\ref{app:phonon_rates}.

\section{\label{sec:results}Results}

We first compare the model with two experimental trends from Sec.~\ref{sec:experiment}: the tuning-dependent ramp-time response and the lower $L_1$ in the configuration with larger qubit-sensor separation.
We then examine control through the sensor operating point and compare the model prediction with an experimental sensor-voltage sweep.

\subsection{\label{subsec:phase_fluctuation}Ramp-time dependence}

\begin{figure*}[t]
    \centering
    \includegraphics[width=\textwidth]{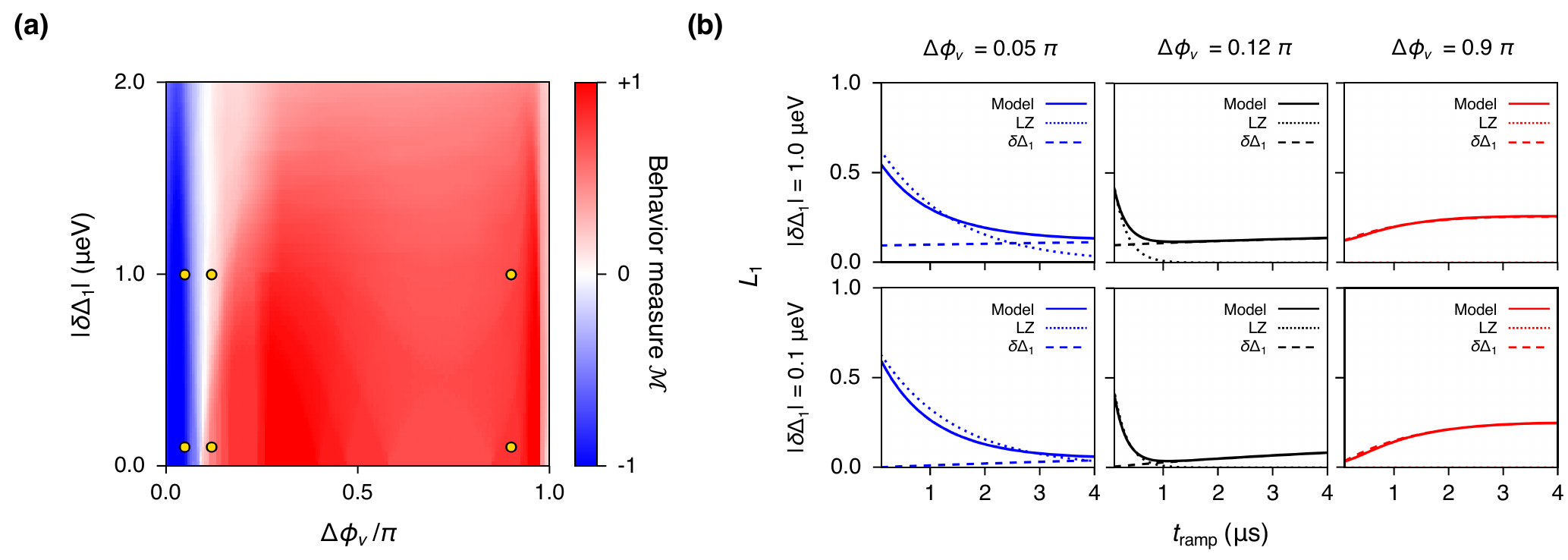}
    \caption{
    \textbf{Ramp-time dependence from multivalley dynamics and sensor-induced fluctuations.}
    Both panels use a fixed sensor voltage $V_{S1} = V_\mathrm{ro}$.
    (a) Behavior measure $\mathcal{M}$ for the ramp-time dependence of the $Q_1$ valley leakage population $L_1$ as a function of the relative valley phase $\Delta\phi_v$ and sensor-induced perturbation magnitude $|\delta\Delta_1|$.
    Values near $+1$ (red) and $-1$ (blue) indicate predominantly increasing and decreasing $L_1$, respectively.
    The measure is averaged over adjacent ramp-time intervals and 16 equally spaced perturbation phases $\theta_1$.
    Yellow circles mark the parameter sets shown in (b).
    (b) Representative $L_1$ traces for $|\delta\Delta_1|=1.0~\text{\textmu}\mathrm{eV}$ (top) and $0.1~\text{\textmu}\mathrm{eV}$ (bottom), evaluated at $\Delta\phi_v=0.05\pi$, $0.12\pi$, and $0.9\pi$ from left to right.
    Solid curves show the full sensor-conditioned density-matrix calculation.
    Dotted curves (``LZ'') show the Landau--Zener diagnostic, while dashed curves (``$\delta\Delta_1$'') show the sensor-conditioned valley-noise diagnostic.
    Both reduced descriptions include finite-temperature phonon transitions.
    Unlike the phase-averaged behavior map in (a), the representative traces in (b) are evaluated at a fixed perturbation phase $\theta_1=\pi/4$.
    Details of the behavior measure and the two population-only diagnostics are given in Appendices~\ref{app:behavior_measure} and \ref{app:reduced_lz_noise}, respectively.
    }
    \label{fig:simulation_regimes}
\end{figure*}

As observed experimentally in Sec.~\ref{subsec:rabi_chevron}, the ramp-time dependence of $L_1$ can be increasing, decreasing, or nonmonotonic.
To understand the origin of these distinct responses, we vary the relative valley phase $\Delta\phi_v$ and the sensor-induced perturbation magnitude $|\delta\Delta_1|$.
The relative valley phase redistributes tunneling among valley branches, while the perturbation magnitude controls the strength of the sensor-induced modification of the local valley coupling.
Figure~\ref{fig:simulation_regimes}(a) summarizes the resulting ramp-time trends.

\subsubsection{\label{subsubsec:behavior_measure}Behavior measure}

To characterize the ramp-time dependence of $L_1$ across the model parameter space, we introduce a scalar measure of the overall trend.
For fixed $\Delta\phi_v$ and $|\delta\Delta_1|$, we write the complex sensor-induced perturbation as
\begin{equation}
    \delta\Delta_1
    =
    |\delta\Delta_1|e^{i(\phi_1+\theta_1)},
\end{equation}
where $\theta_1$ specifies the perturbation phase relative to the local valley phase $\phi_1$.
For each $\theta_1$, we calculate $L_1$ at a discrete set of ramp times $t_m$ and evaluate the change between adjacent points,
\begin{equation}
    \Delta L_{1,m}(\theta_1)
    =
    L_1(t_{m+1};\theta_1)-L_1(t_m;\theta_1).
\end{equation}
To distinguish systematic increases or decreases from small numerical variations, we apply a thresholded signum function $\operatorname{sgn}_{\epsilon}(x)$, which returns zero for $|x|<\epsilon$ and $\operatorname{sgn}(x)$ otherwise.

Using these adjacent changes, we define the behavior measure
\begin{equation}
    \mathcal{M}
    =
    \left\langle
    \operatorname{sgn}_{\epsilon}
    \left[\Delta L_{1,m}(\theta_1)\right]
    \right\rangle_{m,\theta_1},
    \label{eq:behavior_measure_main}
\end{equation}
where the average is taken over adjacent ramp-time intervals and equally spaced perturbation phases $\theta_1$ at fixed $\Delta\phi_v$ and $|\delta\Delta_1|$.
Values of $\mathcal{M}$ near $+1$ or $-1$ indicate predominantly increasing or decreasing ramp-time responses, respectively.
Intermediate values can reflect reversals, weak changes, or different trends across perturbation phases.
Thus, $\mathcal{M}$ characterizes the overall direction of the ramp-time response rather than the magnitude of $L_1$.
The threshold and phase-sampling conventions are given in Appendix~\ref{app:behavior_measure}.

\subsubsection{\label{subsubsec:valley_phase_fluctuation}Role of valley structure and sensor fluctuations}

The behavior map in Fig.~\ref{fig:simulation_regimes}(a) shows a pronounced dependence of the ramp-time response on the relative valley phase.
Over the parameter range shown, small $\Delta\phi_v$ is associated with predominantly decreasing $L_1$, while large $\Delta\phi_v$ is associated with an increasing response.
Intermediate behavior appears between these regimes.

Through Eq.~\eqref{eq:t_intra_inter_model}, varying $\Delta\phi_v$ changes the relative strengths of the intra- and intervalley tunnel couplings and thereby modifies the multivalley level structure encountered during charge separation.
The resulting ramp-time response, however, is not determined by this redistribution alone.
Instead, it reflects the full multilevel evolution through the sequence of valley-resolved avoided crossings, together with sensor switching and phonon-assisted transitions.
The response also varies with the perturbation magnitude $|\delta\Delta_1|$, although this dependence is weaker over the range shown.
Within the minimal model, $\Delta\phi_v$ accounts for the dominant variation across the map.

Overall, the model produces different ramp-time responses across the parameter range considered, qualitatively consistent with the variation observed between experimental tunings.
Because the valley phases are not independently determined for the experimental tunings, however, we do not associate any individual data set with a specific value of $\Delta\phi_v$.
Accordingly, the precise boundaries between the different ramp-time regimes are model dependent and should be interpreted within the phase-only tunneling description introduced in Sec.~\ref{subsec:valley_coupling}.

\subsubsection{\label{subsubsec:probability-only}Comparison with population-only diagnostics}

To identify the mechanisms underlying the different ramp-time responses, we compare representative full-model traces with two complementary population-only diagnostics in Fig.~\ref{fig:simulation_regimes}(b).
The corresponding parameter sets are marked by yellow circles in the behavior map of Fig.~\ref{fig:simulation_regimes}(a).
The behavior map in Fig.~\ref{fig:simulation_regimes}(a) is averaged over the perturbation phase, whereas the representative traces in Fig.~\ref{fig:simulation_regimes}(b) are evaluated at a fixed value $\theta_1=\pi/4$.

The first diagnostic isolates nonadiabatic ramp dynamics by neglecting sensor-induced fluctuations and describing charge transfer through Landau--Zener transitions together with a finite-temperature phonon bath.
The second is a sensor-conditioned valley-noise diagnostic that retains separate qubit-state populations for the two sensor charge configurations.
It includes sensor-induced fluctuations of the local valley coupling, charge-dependent sensor switching, and the same finite-temperature phonon bath, while taking an adiabatic population limit that omits density-matrix coherences and coherent nonadiabatic Landau--Zener dynamics.
The two diagnostics therefore provide complementary reduced descriptions of the full dynamics, each designed to assess whether a different physical mechanism can reproduce the representative ramp-time trends.

The two diagnostics account for the representative small- and large-$\Delta\phi_v$ trends differently.
At small $\Delta\phi_v$, the Landau--Zener diagnostic captures the decreasing trend of the full calculation, whereas the sensor-conditioned valley-noise diagnostic does not.
This points to nonadiabatic dynamics during the detuning ramp as an important mechanism in the decreasing regime.
At large $\Delta\phi_v$, by contrast, the sensor-conditioned valley-noise diagnostic captures the increasing trend of the full calculation at the representative parameter points shown, whereas the Landau--Zener diagnostic predicts little leakage.
This contrast shows that sensor-induced fluctuations of the local valley coupling can produce the increasing trend at these representative points. It does not establish that this mechanism dominates throughout the large-$\Delta\phi_v$ region, nor do we assign any experimental tuning to a specific value of $\Delta\phi_v$.

Taken together, the diagnostics reveal a phase-dependent shift in the balance between nonadiabatic ramp dynamics and sensor-induced fluctuations of the local valley coupling.
The intermediate regime can reflect a crossover between these limits.
By incorporating both mechanisms and a finite-temperature phonon bath, the full sensor-conditioned density-matrix model provides a unified physical picture in which their changing relative importance produces the different ramp-time responses across parameter space.
The construction and limitations of the two diagnostics are discussed in Appendix~\ref{app:reduced_lz_noise}.

\subsection{\label{subsec:sensor_gate}Qubit-sensor separation and operating-point control}

\begin{figure*}[t]
\centering
\includegraphics[width=17.5cm]{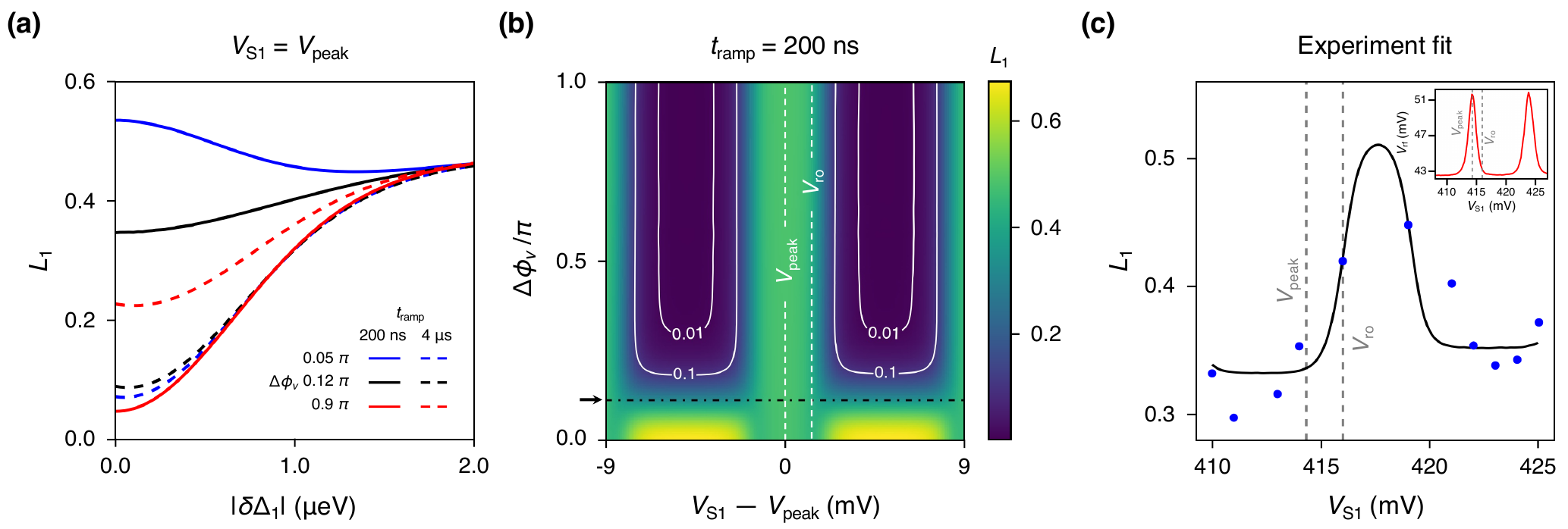}
\caption{
    \textbf{Sensor-induced perturbation and operating-point dependence of the valley leakage population.}
    (a) Calculated $Q_1$ valley leakage population $L_1$ as a function of the sensor-induced perturbation magnitude $|\delta\Delta_1|$ for selected relative valley phases and ramp times, with the sensor operated at its Coulomb peak $V_{\mathrm{peak}}$.
    The perturbation is applied only to $Q_1$, with $\delta\Delta_2=0$ and $\theta_1=\pi/4$.
    (b) Calculated $L_1$ as a function of the sensor operating point $V_{S1}$ and relative valley phase $\Delta\phi_v$ for $t_{\mathrm{ramp}}=200~\mathrm{ns}$, $|\delta\Delta_1|=2~\text{\textmu}\mathrm{eV}$, and $\theta_1=\pi/4$.
    Here, $|\delta\Delta_1|$ is held fixed while $V_{S1}$ modifies the sensor-switching dynamics. The total sensor switching rate is $\Gamma \simeq 2.69~\mathrm{GHz}$ for this map.
    White dashed lines indicate the sensor Coulomb peak $V_{\mathrm{peak}}$ and the reference readout setting $V_{\mathrm{ro}}$.
    The black arrow and horizontal dash-dotted line mark the relative valley phase used for the fitted line cut in (c).
    The voltage is referenced to the central Coulomb peak $V_{\mathrm{peak}}$.
    The spacing between adjacent sensor Coulomb peaks is set to $10~\mathrm{mV}$ based on the measured sensor response.
    At each voltage, the sensor is modeled as a two-state fluctuator using the pair of sensor states associated with the nearest Coulomb peak.
    (c) Experimentally extracted $L_1$ as a function of the $S_1$ plunger voltage in configuration 1, with $t_{\mathrm{ramp}}=200~\mathrm{ns}$.
    At each sweep point, the selected sensor voltage is applied outside the PSB readout interval, including during initialization and microwave manipulation, and the sensor is returned to the same $V_{\mathrm{ro}}$ for the final charge measurement.
    Blue points show the experimental estimates and the black curve shows the fitted model line cut indicated in (b).
    The inset shows the measured reflected sensor signal $V_{\mathrm{rf}}$ and marks $V_{\mathrm{peak}}$ and $V_{\mathrm{ro}}$.
}
\label{fig:sensor_voltage}
\end{figure*}

\subsubsection{\label{subsubsec:sensor_proximity}Comparison with the qubit-sensor separation trend}

As observed experimentally in Fig.~\ref{fig:rabi_chevron}(d), the extracted $L_1$ values generally occupy a lower range in configuration 2, where $Q_1$ is farther from the charge sensor $S_1$.
To examine whether sensor backaction can contribute to this difference, we vary the sensor-induced perturbation of the local valley coupling introduced in Sec.~\ref{subsec:sensor_fluctuation}.
Its magnitude is expected to decrease as the qubit-sensor separation increases.
An order-of-magnitude estimate of this spatial dependence is given in Appendix~\ref{app:sensor_displacement_estimate}.

Figure~\ref{fig:sensor_voltage}(a) shows the calculated $L_1$ as the perturbation magnitude $|\delta\Delta_1|$ is varied.
The calculation is shown for several relative valley phases and ramp times, with the perturbation phase fixed at $\theta_1=\pi/4$.
For most of the parameter sets shown, decreasing $|\delta\Delta_1|$ leads to a lower $L_1$.
This trend is qualitatively consistent with the lower range of extracted leakage estimates observed in configuration 2.
Because $|\delta\Delta_1|$ is not directly calibrated to the physical qubit-sensor distance, however, we restrict the comparison to this qualitative tendency.

Notably, a finite $L_1$ remains as $|\delta\Delta_1|\rightarrow0$.
This limit removes the explicit sensor-induced perturbation of the local valley coupling, but charge-dependent sensor switching remains active and can still dephase coherences between the $(4,0)$ and $(3,1)$ sectors.
It therefore does not represent a fully sensor-free limit.
Further details are given in Appendix~\ref{app:sensor_fluctuator}.

\subsubsection{\label{subsubsec:sensor_prediction}Predicted control through the sensor operating point}

Beyond the dependence on the sensor-induced perturbation magnitude considered above, the sensor operating point provides a second control parameter for the initialized valley population without changing the qubit-sensor geometry. 
Unlike varying $|\delta\Delta_1|$, changing the sensor operating point leaves the valley-coupling perturbation fixed and instead modifies the sensor-switching dynamics. 
According to Eq.~\eqref{eq:sensor_switching_rates_main}, the sensor voltage sets the loading and unloading rates between the two sensor charge configurations and thereby controls their relative occupations. 
Because these rates also depend on the double-dot charge sector, the sensor-switching dynamics evolve as the system is transferred from $(4,0)$ to $(3,1)$ during initialization.

Figure~\ref{fig:sensor_voltage}(b) shows the calculated $L_1$ as a function of $V_{S1}-V_{\mathrm{peak}}$ and $\Delta\phi_v$ for $t_{\mathrm{ramp}}=200~\mathrm{ns}$, $|\delta\Delta_1|=2~\text{\textmu}\mathrm{eV}$, and $\theta_1=\pi/4$.
The sensor charge-state model is described in Appendix~\ref{app:sensor_fluctuator}.
The ramp time matches that used in the experimental sensor-voltage sweep, and the calculation includes the post-ramp waiting interval defined in Sec.~\ref{subsec:detuning_ramp}.
The resulting $L_1$ represents the valley leakage population prepared during the initialization stage, before microwave manipulation.

The resulting map shows that the operating-point response changes qualitatively with the relative valley phase.
At small $\Delta\phi_v$, $L_1$ is reduced near the sensor Coulomb peak $V_{\mathrm{peak}}$, whereas at large $\Delta\phi_v$ the same region exhibits enhanced leakage.
Thus, changes in the sensor-switching dynamics can either suppress or enhance valley leakage depending on the relative valley phase.
In particular, operating the sensor near its Coulomb peak does not necessarily minimize the initialized leakage population.
These results motivate an experimental examination of the sensor operating-point dependence, which is described next.

\subsubsection{\label{subsubsec:sensor_experiment}Experimental sensor-voltage sweep}

To examine the predicted dependence on the sensor operating point, we sweep the $S_1$ plunger voltage in configuration 1 at fixed $t_{\mathrm{ramp}}=200~\mathrm{ns}$ and extract $L_1$ from frequency-resolved Rabi measurements.
At each sweep point, the selected sensor voltage is applied during initialization and microwave manipulation.
For PSB readout, the sensor is returned to the same $V_{\mathrm{ro}}$, maintaining a fixed readout condition throughout the sweep.

Figure~\ref{fig:sensor_voltage}(c) shows the extracted $L_1$ as a function of the sensor voltage.
As $V_{S1}$ is varied from $410$ to $425~\mathrm{mV}$, the extracted population ranges approximately from $0.30$ to $0.45$ and exhibits a nonmonotonic dependence.
The inset shows the measured reflected sensor signal $V_{\mathrm{rf}}$, with the Coulomb peak $V_{\mathrm{peak}}$ and the fixed readout setting $V_{\mathrm{ro}}$ indicated.
Notably, the largest extracted leakage population occurs away from $V_{\mathrm{peak}}$, showing that the observed dependence is not simply centered on the sensor Coulomb peak.

To compare this behavior with the model, we fit a fixed-$\Delta\phi_v$ line cut of the calculated map in Fig.~\ref{fig:sensor_voltage}(b) to the experimental data.
The fitting uses a horizontal offset to align the model relative-voltage coordinate with the experimental sensor voltage, together with a vertical scale and offset.
The best fit yields $\Delta\phi_v/\pi\simeq0.11$ and a sensor switching rate $\Gamma\simeq2.69~\mathrm{GHz}$.
The corresponding line cut is marked by the black arrow and horizontal dash-dotted line in Fig.~\ref{fig:sensor_voltage}(b), and the fitted curve is shown in black in Fig.~\ref{fig:sensor_voltage}(c).
The precise fitting parameters are provided in Appendix~\ref{app:numerical_parameters}.
The fitted curve captures the overall nonmonotonic response, illustrating how the sensor-conditioned model can account for the observed operating-point dependence.

\section{\label{sec:discussion}Discussion and conclusions}

These results suggest that optimizing valley initialization requires considering the full preparation dynamics rather than the detuning ramp alone.
The different ramp-time responses reflect the interplay of coherent charge separation, local valley structure, phonon transitions, and sensor-induced fluctuations.
The reduced diagnostics illustrate how nonadiabatic transitions and sensor-induced fluctuations contribute to these responses under representative conditions.

The role of the charge sensor also has implications for controlling valley initialization.
The generally lower leakage observed in the more distant gate configuration is qualitatively consistent with the model trend toward reduced leakage at small sensor-induced perturbations of the local valley coupling, although changes in confinement and local valley structure prevent a direct attribution to sensor separation alone.
Beyond this proximity-related trend, our model shows that changing the sensor operating point can suppress or enhance leakage depending on the relative valley phase, even at a fixed magnitude of the sensor-induced perturbation.
This dependence provides a means of controlling the initialized valley population beyond adjustments to the detuning ramp.
Importantly, the sensor operating point can be varied during initialization and returned to a fixed setting for PSB readout, allowing the preparation and readout conditions to be controlled separately.

Although the model captures the observed nonmonotonic sensor-voltage dependence, this agreement does not uniquely establish sensor-induced valley redistribution during initialization as its origin.
Varying the sensor plunger voltage can also modify the qubit electrostatic environment and tunnel couplings.
In addition, the same sensor voltage is maintained during microwave manipulation, which may affect the measured spin response.
The interpretation of the Rabi amplitude ratio as $L_1$ also relies on the branch-response assumptions discussed in Appendix~\ref{app:measurement}.
The extracted voltage dependence can therefore reflect both changes in the initialized valley population and changes in the subsequent spin response.

Despite these limitations, the model provides a physical perspective on charge-sensor backaction beyond its established effects on electronic coherence~\cite{Haldar2025ChargeSensorBackaction} and spin qubit coherence and control~\cite{Park2025PassiveSuppression}.
In particular, our model shows that sensor charge fluctuations can also redistribute valley populations during initialization, before spin manipulation begins.
This distinction suggests that characterizing sensor backaction through coherence measurements alone may not fully capture its influence on state preparation.

The preparation-stage role of sensor backaction could be examined more directly through independent scans of the ramp time, post-ramp waiting time, and sensor operating point.
In particular, varying the sensor voltage only during initialization, while compensating the qubit potentials and keeping the microwave manipulation and readout conditions fixed, would help distinguish its initialization-stage effects from changes in the subsequent spin response.
In the present protocol, $L_1$ is probed after a fixed waiting time of $t_{\mathrm{wait}}=100~\text{\textmu}\mathrm{s}$, so varying this interval could help distinguish population transfer during charge separation from subsequent relaxation and sensor-conditioned redistribution.
Shorter waiting times could reveal transient excited-valley populations that may relax before the spin probe.
Combined with control over the sensor operating point, these measurements could also explore the possibility of intentionally preparing excited-valley populations, provided that their lifetimes and preparation fidelities can be characterized.

Further quantitative tests would benefit from independent constraints on the valley spectrum and sensor dynamics.
Microwave and detuning-dependent spectroscopy can characterize valley splittings and tunnel couplings~\cite{Borjans2021IntervalleyTunnel, Reily2026DAXS}, while phase-sensitive characterization can constrain complex valley-coupling parameters~\cite{King2026ValleyCouplings}.
Combined with sensor-switching measurements, these inputs would support a more quantitative comparison between experiment and theory and help distinguish the contributions of different dynamical processes to valley initialization.

In conclusion, our results highlight the interplay of coherent charge-separation dynamics, local valley structure, and environmental fluctuations in valley initialization in silicon quantum dots.
In particular, our model shows that charge-sensor backaction can modify the valley population prepared before spin manipulation, with the direction of its effect depending on the relative valley phase.
Importantly, the sensor operating point can be tuned during initialization and restored to its original setting for PSB readout, offering a means of controlling valley leakage without compromising readout performance.
These findings suggest that controlling the sensor operating point could provide an additional means of improving valley initialization in silicon spin-qubit devices.

\begin{acknowledgments}

C.~P. thanks Minyoung Kim for helpful discussions.
This work was supported by grants from the National Research Foundation of Korea (NRF) funded by the Korean Government [Ministry of Science and ICT (MSIT)] (Grants RS-2023-00283291, RS-2023-NR077112, RS-2024-00413957, and Quantum Technology R\&D Leading Program (Quantum Computing) (Grant RS-2024-00442994)),
a core center program grant funded by the Ministry of Education (No. 2021R1A6C101B418),
and the Global Research Cluster program of Samsung Advanced Institute of Technology.
This research was also conducted as part of an R\&D project supported by SDT Inc.

\end{acknowledgments}   

\section*{Author contributions}

C.~P. developed the theoretical model, performed the numerical simulations, analyzed the data, and wrote the manuscript.
J.~P. fabricated the device and performed the measurements.
L.~E.~A.~S. and D.~D.~E. developed and characterized the heterostructure under the supervision of G.~S.
D.~K. supervised the project.

\section*{Data availability}

The data that support the findings of this study are available from the corresponding author upon reasonable request.

\appendix

\section{\label{app:setup}Device and measurement setup}

The device, cryogenic setup, electron-temperature characterization, and measurement electronics are described in Ref.~\cite{Park2026HighlyTunable}.
Measurements were performed under an in-plane magnetic field of $0.44~\mathrm{T}$.
Virtual gates compensate shifts in dot electrochemical potentials without independently fixing every tunnel coupling.
Sensor $S_1$ distinguishes the $(4,0)$ and $(3,1)$ charge sectors through the reflected signal $V_{\mathrm{rf}}$.

\begin{figure}[tbp]
    \centering
    \includegraphics[width=8cm]{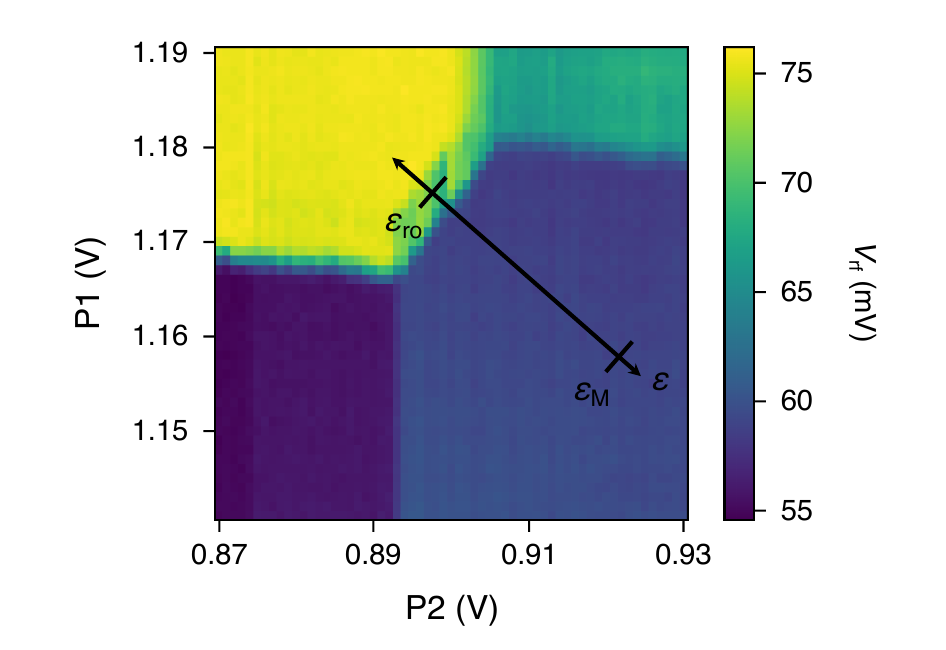}
    \caption{
    \textbf{Charge stability diagram and detuning coordinate.}
    Charge stability diagram measured through the reflected sensor signal $V_{\mathrm{rf}}$ near the $(4,0)$--$(3,1)$ charge transition.
    P1 and P2 label the two virtualized plunger gates.
    The double-headed arrow identifies the detuning axis $\varepsilon$.
    The marks $\varepsilon_{\mathrm{ro}}$ and $\varepsilon_{\mathrm{M}}$ indicate the PSB readout detuning and the detuning used during the wait and microwave pulse, respectively.
    }
    \label{fig:device_appendix}
\end{figure}

Figure~\ref{fig:device_appendix} shows the measured charge stability diagram near the $(4,0)$--$(3,1)$ transition. The double-headed diagonal arrow identifies the detuning axis $\varepsilon$ in the plunger-gate plane. The marked values $\varepsilon_{\mathrm{ro}}$ and $\varepsilon_{\mathrm{M}}$ denote the conditions for PSB readout and for the post-ramp waiting interval and microwave pulse, respectively. The detuning ramp between these conditions is shown in Fig.~\ref{fig:rabi_chevron}(b).

\section{\label{app:measurement}PSB readout, feedback initialization, and Rabi-chevron fitting}

In this appendix, we describe PSB charge-state assignment, feedback initialization, and the two-resonance Rabi fit used to extract $L_1$.
During PSB readout, a singlet-like $(3,1)$ state can reach $(4,0)$, whereas polarized triplets are blocked when the required excited state lies outside the readout window~\cite{Ono2002, Petta2005, Fogarty2018IntegratedSilicon}.
As in Ref.~\cite{Park2026HighlyTunable}, we use parity-mode readout, which does not resolve $S$ and $T_0$ within the odd-parity sector~\cite{Takeda2024Parity}.

At $\varepsilon_{\mathrm{ro}}$, we fit the digitized sensor-signal histogram with a two-Gaussian mixture, following the charge-readout calibration described in Ref.~\cite{Park2026HighlyTunable},
\begin{equation}
    p(x)=
    \frac{w}{\sqrt{2\pi}\sigma_1}e^{-\frac{(x-\mu_1)^2}{2\sigma_1^2}}
    +\frac{1-w}{\sqrt{2\pi}\sigma_2}e^{-\frac{(x-\mu_2)^2}{2\sigma_2^2}}.
\end{equation}
Here $x$ is the sensor signal, $w$ is the mixture weight, and $\mu_j$ and $\sigma_j$ are the mean and standard deviation of charge-state distribution $j$, respectively.
We set the charge-assignment threshold from this fit.

The charge-assignment threshold is also used for feedback preparation.
An accepted $(4,0)$ outcome starts the initialization sequence.
A blocked $(3,1)$ outcome triggers a conditional $\pi$ pulse at $\varepsilon_{\mathrm{M}}$, followed by another check at $\varepsilon_{\mathrm{ro}}$.
The feedback procedure uses two charge-check rounds with conditional rotations.
The main-text model begins after an accepted $(4,0)$ outcome.

After the initialization ramp and waiting interval, we fit each Rabi-chevron map to two Rabi components,
\begin{equation}
    P_{(3,1)}^{\mathrm{fit}}
    =\sum_{a=1}^{2}A_a\frac{\Omega_a^2}{\Omega_{a,\mathrm{eff}}^2}
    \sin^2\left(
        \frac{\Omega_{a,\mathrm{eff}}t_{\mathrm{MW}}}{2}
        +\varphi_a
    \right),
    \label{eq:double_rabi_fit}
\end{equation}
where $\Delta_a=2\pi(f_{\mathrm{MW}}-f_{0a})$ and 
$\Omega_{a,\mathrm{eff}}=\sqrt{\Omega_a^2+\Delta_a^2}$.
Here $f_{0a}$, $\Omega_a$, and $\varphi_a$ denote the resonance frequency, angular Rabi frequency, and phase offset of component $a$, respectively.
The amplitudes $A_1$ and $A_2$ correspond to the intended and unintended $Q_1$ valley branches.
We use a fixed response model without an additional baseline or decay envelope; the fitted values are point estimates.
The leakage-population estimator is
\begin{equation}
    L_1
    =
    \frac{A_2}{A_1+A_2}.
    \label{eq:rabi_leakage_estimator}
\end{equation}

Interpreting the amplitude ratio as a valley population requires valid branch assignments and comparable or independently corrected branch-dependent drive and readout responses.
Additional response channels or failure to reach $(3,1)$ must be negligible or characterized separately.

\section{\label{app:triplet_leakage}Triplet channels}

\begin{figure}[tbp]
    \centering
    \includegraphics[width=8cm]{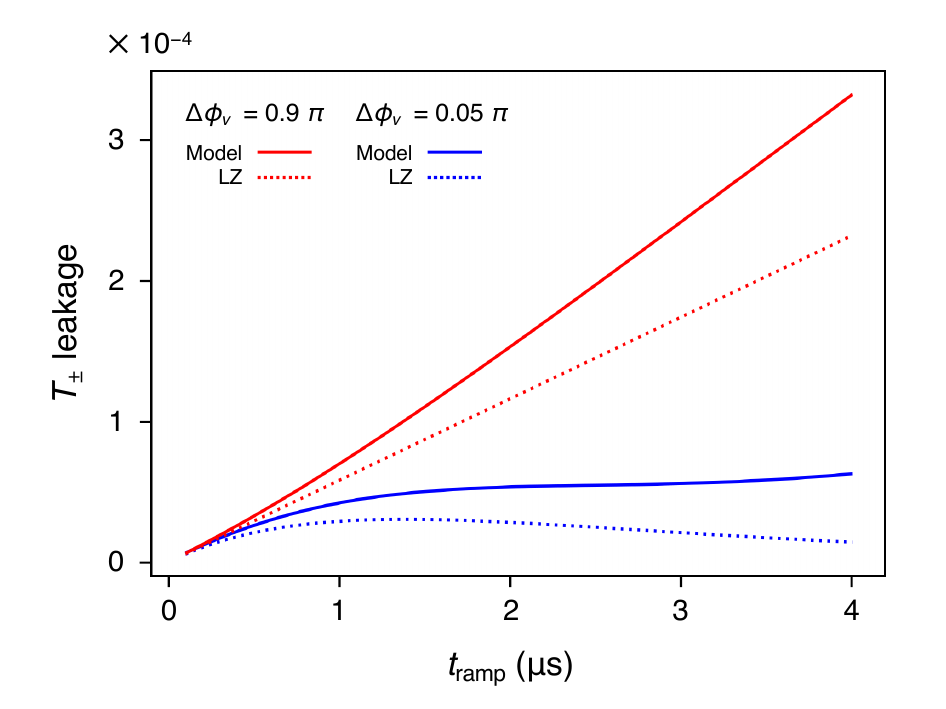}
    \caption{
    \textbf{Polarized-triplet leakage estimate.}
    Solid lines show the density-matrix calculation of the polarized-triplet leakage $L_{\mathrm{even}}$, and dotted lines show the independent-crossing Landau--Zener estimate.
    The calculated polarized-triplet population remains at the $10^{-4}$ level in the relevant ramp-time range.
    }
    \label{fig:triplet_even_appendix}
\end{figure}

In this appendix, we estimate the contributions of polarized-triplet channels omitted from the five-singlet-state model.
Spin-valley coupling can induce spin-changing transitions~\cite{Hao2014, Jock2022, Cai2023}, but the measurements show no separately resolved polarized-triplet leakage.
The $T_0$ state is not distinguished from $S$ by the odd-parity readout, so its possible influence cannot be bounded from this signal alone.

We define the total polarized-triplet leakage population as
$L_{\mathrm{even}}=L_{T_-}+L_{T_+}$,
where $L_{T_-}$ and $L_{T_+}$ denote the populations of the corresponding polarized-triplet states after initialization.
We estimate $L_{\mathrm{even}}$ using independent Landau--Zener crossings and a density-matrix calculation that includes phonon transitions during the ramp and subsequent wait.
As shown in Fig.~\ref{fig:triplet_even_appendix}, both estimates remain at the $10^{-4}$ level over the reported ramp-time range.
The resulting polarized-triplet leakage is much smaller than the valley leakage populations studied here and is therefore neglected in our minimal model.

\section{\label{app:valley_theory}Valley splitting and local valley phase}

In this appendix, we relate the local valley coupling to confinement and alloy disorder.
In the envelope approximation, we write $\psi_\pm(\mathbf r)=e^{\pm ik_0z}\psi_{\mathrm{env}}(\mathbf r)$ and
\begin{equation}
    \Delta=\int\mathrm{d}^3r\,e^{-2ik_0z}U_{\mathrm{qw}}(\mathbf r)|\psi_{\mathrm{env}}(\mathbf r)|^2,
\end{equation}
so that $E_v=2|\Delta|$ and $\phi=\arg\Delta$~\cite{Friesen2007, Saraiva2009, Saraiva2011, Friesen2010, Culcer2010}.
Here $k_0$ is the wave vector of the two conduction-band valleys along the growth direction $z$, $U_{\mathrm{qw}}(\mathbf r)$ is the quantum-well potential, and $\psi_{\mathrm{env}}$ is the envelope wave function.
This effective-envelope expression leaves lattice-periodic Bloch factors implicit.
Disorder and confinement modify the local coupling~\cite{Gamble2013, Lima2023Interface, Lima2024ValleySize}.

For random-alloy disorder, we separate the coupling into deterministic and random contributions~\cite{PaqueletWuetz2022, Losert2023, Losert2024Strategies},
\begin{equation}
	\Delta
	=
	\Delta_{\mathrm{det}}+\Delta_{\mathrm{rand}},
	\label{eq:delta_decomposition}
\end{equation}
where $\Delta_{\mathrm{det}}$ follows the average well profile.
Approximating $\Delta_{\mathrm{rand}}$ as circular complex Gaussian gives
\begin{equation}
	p(\Delta_{\mathrm{rand}})
	=
	\frac{1}{\pi\sigma_\Delta^2}
	\exp\left(-\frac{|\Delta_{\mathrm{rand}}|^2}{\sigma_\Delta^2}\right),
	\label{eq:complex_delta_distribution}
\end{equation}
with variance $\sigma_\Delta^2/2$ in each real component.
The magnitude $|\Delta|$ follows a Rice distribution for nonzero $\Delta_{\mathrm{det}}$.
In the disorder-dominated limit $\Delta_{\mathrm{det}}\to0$, it approaches a Rayleigh distribution, giving a mean valley splitting $\overline E_v=\sqrt\pi\sigma_\Delta$.

For lateral Gaussian confinement, the spatial covariance of the valley coupling is given by~\cite{Losert2024Strategies}
\begin{equation}
    \begin{aligned}
    \mathrm{Cov}[X(\mathbf r),X(\mathbf r')]
      =\frac{\sigma_\Delta^2}{2}C(\delta\mathbf r),\\
    C(\delta\mathbf r)
      =\exp\!\left[
      -\frac{\delta x^2}{2a_x^2}
      -\frac{\delta y^2}{2a_y^2}
      \right],
    \end{aligned}
    \label{eq:delta_covariance}
\end{equation}
where $X=\mathrm{Re}\,\Delta$ or $\mathrm{Im}\,\Delta$ and $\delta\mathbf r=\mathbf r-\mathbf r'$.
Here $a_x$ and $a_y$ are the characteristic lateral confinement lengths, and $\delta x$ and $\delta y$ are the components of $\delta\mathbf r$.
This spatial dependence motivates the sensor-induced perturbation associated with dot displacement discussed below.
The valley-resolved tunneling terms in Eq.~\eqref{eq:t_intra_inter_model} arise from the mismatch between local valley eigenbases.
No independent bare-valley-flip tunneling term is introduced~\cite{Borjans2021IntervalleyTunnel}.

\section{\label{app:sensor_fluctuator}Sensor-induced fluctuation model}

In this appendix, we construct the sensor-conditioned fluctuation model and estimate the perturbation scale associated with dot displacement.

\subsection{Sensor-conditioned Hamiltonians}

Taking sensor state $-$ as the reference, we use
\begin{equation}
    \Delta_i^{(-)}=\Delta_i,
    \quad
    \Delta_i^{(+)}=\Delta_i+\delta\Delta_i,
    \label{eq:sensor_reference_difference_model}
\end{equation}
where $\delta\Delta_i$ is defined in Eq.~\eqref{eq:delta_sensor_model}.
In the fixed valley eigenbasis of the reference sensor state, the change $\delta\Delta_i$ generates the splitting shift $\delta E_{vi}$ and mixing term $\delta v_i$.
Although diagonalizing the perturbed local valley Hamiltonians also changes the effective valley-resolved tunnel amplitudes, these basis rotations are already captured by the mixing terms.
We therefore do not add separate phase-derived tunnel corrections to $\delta H_{S1}$, and neglect independent changes to the bare interdot tunneling.

The resulting five-level perturbation is
\begin{widetext}
\begin{equation}
    \delta H_{S1}
    =
    \begin{pmatrix}
    0 & 0 & 0 & 0 & 0 \\
    0 & -(\delta E_{v1}+\delta E_{v2})/2 & \delta v_1 & \delta v_2 & 0 \\
    0 & \delta v_1 & (\delta E_{v1}-\delta E_{v2})/2 & 0 & \delta v_2 \\
    0 & \delta v_2 & 0 & (-\delta E_{v1}+\delta E_{v2})/2 & \delta v_1 \\
    0 & 0 & \delta v_2 & \delta v_1 & (\delta E_{v1}+\delta E_{v2})/2
    \end{pmatrix}
\label{eq:sensor_deltaH_matrix_main}
\end{equation}
\end{widetext}
The diagonal terms shift the separated-state energies relative to $|S_0\rangle$, while $\delta v_i$ mixes local valley states in the fixed reference basis.

\subsection{\label{app:delta_delta_distribution}Perturbation from dot displacement}

A sensor-induced displacement $\delta\mathbf r_i$ of dot $Q_i$ from its reference position $\mathbf r_i$ changes the coupling by
\begin{equation}
    \delta\Delta_i=\Delta(\mathbf r_i+\delta\mathbf r_i)-\Delta(\mathbf r_i).
    \label{eq:app_delta_delta_def}
\end{equation}
If the deterministic contribution varies slowly, the mean change is negligible. The circular complex Gaussian disorder field in Appendix~\ref{app:valley_theory} gives
\begin{equation}
    p(\delta\Delta_i|\delta\mathbf{r}_i)
	=
	\frac{1}{\pi\sigma_{\delta\Delta,i}^2}
	\exp\left[
	-\frac{|\delta\Delta_i|^2}{\sigma_{\delta\Delta,i}^2}
	\right]
	\label{eq:app_delta_delta_distribution}
\end{equation}
where
\begin{equation}
    \sigma_{\delta\Delta,i}^2
    \equiv\langle|\delta\Delta_i|^2\rangle
    =2\sigma_\Delta^2[1-C(\delta\mathbf r_i)],
    \label{eq:app_delta_delta_variance}
\end{equation}
with a Rayleigh-distributed magnitude.
For displacements small compared with the confinement lengths,
\begin{equation}
    \sigma_{\delta\Delta,i}^2\simeq
    \sigma_\Delta^2\left(\frac{\delta x_i^2}{a_x^2}+\frac{\delta y_i^2}{a_y^2}\right).
    \label{eq:app_delta_delta_small_displacement}
\end{equation}
These ensemble relations determine a typical perturbation scale, not the coupling change in a particular disorder realization.
The uniform scan of perturbation phase in Fig.~\ref{fig:simulation_regimes}(a) is not a sampling of this distribution.

\subsection{\label{app:sensor_displacement_estimate}Electrostatic displacement estimate}

To estimate the scale of $\delta\mathbf r_i$, we model one additional sensor electron and the qubit density by
\begin{align}
    p_{S_1}(\mathbf r)
    &=
    \frac{e^{-(x^2+y^2)/a_{S1}^2-z^2/a_z^2}}{\pi^{3/2}a_{S1}^2a_z},\\
    p_{Q_i}(\mathbf r)
    &=
    \frac{e^{-[(x-d_i)^2+y^2]/a_Q^2-z^2/a_z^2}}{\pi^{3/2}a_Q^2a_z},
    \label{eq:app_sensor_gaussian_density}
\end{align}
with illustrative parameters $a_Q=20~\mathrm{nm}$, $a_z=2~\mathrm{nm}$, $d_1=150~\mathrm{nm}$, $d_2=240~\mathrm{nm}$, and $a_{S1}=20$--$80~\mathrm{nm}$.
Here $d_i$ is the lateral sensor-to-dot separation, $a_{S1}$ and $a_Q$ are lateral confinement lengths, and $a_z$ is the vertical confinement length.
The unscreened Coulomb interaction is
\begin{equation}
    U_{\mathrm C}^{(i)}(d_i)
    =
    \frac{e^2}{4\pi\epsilon_0\epsilon_{\mathrm{Si}}}
    \int d^3\mathbf r\,d^3\mathbf r'\,
    \frac{p_{Q_i}(\mathbf r)p_{S_1}(\mathbf r')}{|\mathbf r-\mathbf r'|},
    \label{eq:app_sensor_coulomb_energy}
\end{equation}
where $\epsilon_{\mathrm{Si}}=11.7$ is the relative permittivity of silicon.
The force $F_{x,i}^{(0)}=-\partial U_{\mathrm C}^{(i)}/\partial d_i$ shifts a harmonically confined dot by
\begin{equation}
    |\delta\mathbf r_i|_0
    \simeq
    \frac{|F_{x,i}^{(0)}|}{m_t\omega_Q^2},
    \quad
    a_Q=\sqrt{\frac{\hbar}{m_t\omega_Q}},
    \label{eq:app_sensor_displacement_linear}
\end{equation}
Here $m_t=0.19m_e$ is the transverse effective mass in silicon~\cite{Zwanenburg2013}, with $m_e$ the free-electron mass.
The angular confinement frequency $\omega_Q$ is set by $a_Q$, giving $\hbar\omega_Q\simeq1.00~\mathrm{meV}$.
A grounded screening plane at a distance $h_{\mathrm{scr}}=30~\mathrm{nm}$ from the dot plane gives the point-charge force reduction
\begin{equation}
    \eta_{\mathrm{scr}}(d_i)
    =
    1-
    \frac{d_i^3}{(d_i^2+4h_{\mathrm{scr}}^2)^{3/2}}.
    \label{eq:app_screening_factor}
\end{equation}
We apply $\eta_{\mathrm{scr}}(d_1)=0.200$ and $\eta_{\mathrm{scr}}(d_2)=0.087$ to the density-averaged displacements as an approximate screening correction.
For $a_{S1}=20$--$80~\mathrm{nm}$, the screened displacement estimate yields $|\delta\mathbf r_1|\simeq0.45$--$0.58~\mathrm{nm}$ and $|\delta\mathbf r_2|\simeq0.075$--$0.083~\mathrm{nm}$.
The much smaller displacement of $Q_2$ motivates the approximation $\delta\Delta_2=0$.
Taking $|\delta\mathbf r_1|=0.4~\mathrm{nm}$, $a_x=20~\mathrm{nm}$, and $\overline E_v=200~\text{\textmu}\mathrm{eV}$, Eq.~\eqref{eq:app_delta_delta_small_displacement} gives $\sigma_{\delta\Delta,1}\simeq2.26~\text{\textmu}\mathrm{eV}$ and $\langle|\delta\Delta_1|\rangle\simeq2.0~\text{\textmu}\mathrm{eV}$.
These estimates support the order of magnitude of the valley-coupling perturbation used in the model but do not constitute a quantitative calibration of the device parameters.

\subsection{Charge-state-dependent switching rates}

We represent the sensor by a ladder of states with different electron occupations, coupled to source and drain reservoirs~\cite{VanDerWiel2002}.
Transitions between adjacent sensor states correspond to Coulomb peaks.
At each applied sensor voltage $V_{S1}$, we select the sensor-state transition corresponding to the nearest Coulomb peak in the reference ladder, whose voltage is denoted by $V_{\mathrm{sel}}$.
The two states connected by this transition define a local two-state fluctuator common to both double-dot charge sectors.
The remaining sensor states are not included in the dynamics.
The bare tunnel rates between the sensor and the source and drain are $\Gamma_S$ and $\Gamma_D$, respectively, and the reservoir chemical potentials are $\mu_S$ and $\mu_D$.
For double-dot charge sector $q$, the sensor level is $E_q=\alpha_S V_q^{\mathrm{loc}}$, where $V_q^{\mathrm{loc}}$ is the local voltage detuning defined below.
The electron loading and unloading rates are
\begin{align}
    W_{-\to+}^{(q)}
    &=\sum_{\nu\in\{S,D\}}
    \Gamma_\nu f(E_q-\mu_\nu,T),\\
    W_{+\to-}^{(q)}
    &=\sum_{\nu\in\{S,D\}}
    \Gamma_\nu[1-f(E_q-\mu_\nu,T)].
    \label{eq:app_sensor_reservoir_rates}
\end{align}
Here $f(E,T)=[1+\exp(E/k_B T)]^{-1}$ is the Fermi function, $\nu\in\{S,D\}$ labels the source and drain reservoirs, and the chemical potentials are measured from a common energy reference.
In the linear-response limit $\mu_S\simeq\mu_D$, taking their common value as zero gives Eq.~\eqref{eq:sensor_switching_rates_main}, with $\Gamma=\Gamma_S+\Gamma_D$.
For constant tunnel rates, the linear-response sensor conductance $G\propto(\Gamma_S\Gamma_D/\Gamma)(-\partial f/\partial E)$ peaks at charge degeneracy.

Using the $(3,1)$ sector as the reference for the Coulomb-peak positions, we define the charge-dependent sensor-level voltages $V_q$ relative to the central peak $V_{\mathrm{peak}}$,
\begin{equation}
	V_{(3,1)}
	=
	V_{S1}-V_{\mathrm{peak}},
	\quad
	V_{(4,0)}
	=
	V_{S1}-V_{\mathrm{peak}}-\Delta V,
	\label{eq:app_sensor_voltage_shift}
\end{equation}
where $\Delta V=1.0~\mathrm{mV}$ is the shift of the sensor-level voltage between the two double-dot charge sectors.
The spacing between adjacent sensor Coulomb peaks is set to $10~\mathrm{mV}$ based on the measured sensor response.
This spacing is distinct from $\Delta V$.
The local voltage detuning is $V_q^{\mathrm{loc}}=V_q-(V_{\mathrm{sel}}-V_{\mathrm{peak}})$, where the selected peak $V_{\mathrm{sel}}$ is determined by $V_{S1}$ and does not depend on $q$.
The illustrative readout reference in Fig.~\ref{fig:sensor_voltage}(b) is placed at $V_{\mathrm{ro}}-V_{\mathrm{peak}}=1.3~\mathrm{mV}$, corresponding to sensor-level detunings of $1.3$ and $0.3~\mathrm{mV}$ for the $(3,1)$ and $(4,0)$ charge sectors, respectively.

The five-state switching-rate matrices are
\begin{equation}
    W_{\pm\to\mp}
    =W_{\pm\to\mp}^{(4,0)}|S_0\rangle\langle S_0|
    +W_{\pm\to\mp}^{(3,1)}\Pi_{31}.
    \label{eq:W_matrix_main}
\end{equation}
Their nonnegative diagonal entries distinguish the charge sectors but not valley branches within a sector.
In the joint sensor-charge and five-state space, we denote the joint density operator by $\rho_{\mathrm{joint}}$.
Its sensor-diagonal blocks are the subnormalized conditional density matrices $\rho_s$ introduced in Eq.~\eqref{eq:rho_reconstruct_model}.
The associated sensor jump operators are defined together with $\rho_{\mathrm{joint}}$ as follows.
\begin{equation}
    \begin{aligned}
    \rho_{\mathrm{joint}}&=\sum_{s=\pm}|s\rangle\langle s|\otimes\rho_s,\\
    J_{\mp\to\pm}^{\mathrm{S1}}
    &=|\pm\rangle\langle\mp|\otimes\sqrt{W_{\mp\to\pm}}.
    \end{aligned}
    \label{eq:joint_sensor_jumps}
\end{equation}
The matrix square roots are positive semidefinite and diagonal.
The subnormalized $\rho_\pm$ satisfy $\operatorname{Tr}(\rho_++\rho_-)=1$.
Tracing out the sensor gives the physical five-state density matrix $\rho=\rho_++\rho_-$.
This joint-space representation reproduces the switching terms in Eq.~\eqref{eq:conditional_master_model} and specifies a phenomenological completely positive model rather than a microscopic transport derivation.

Because switching rates depend on the double-dot charge sector, they can dephase coherence between localized states $a$ and $b$ even when $\delta H_{S1}=0$.
Writing $\rho_{ab}=\langle a|\rho|b\rangle$ for localized states $a$ and $b$, the contribution from sensor switching to its time derivative is
\begin{equation}
\left.\dot\rho_{ab}\right|_{\mathrm{sw}}
=-\frac{1}{2}\sum_{s=\pm}
\left(\sqrt{w_{s,a}}-\sqrt{w_{s,b}}\right)^2(\rho_s)_{ab},
\label{eq:switching_dephasing}
\end{equation}
where $(\rho_s)_{ab}=\langle a|\rho_s|b\rangle$ and $w_{\pm,a}=\langle a|W_{\pm\to\mp}|a\rangle$ is the switching-out rate from sensor state $\pm$ for localized state $a$.
The subscript $\mathrm{sw}$ denotes only the sensor-switching contribution, not the complete time derivative.
This contribution vanishes for identical rates but not generally between charge sectors, so $\delta\Delta_1=0$ need not be a sensor-free limit.

\subsection{\label{app:sensor_stationary_interpretation}Stationary interpretation and leakage basis}

For a fixed double-dot charge sector $q$, the stationary sensor probabilities are
\begin{equation}
    p_+^{(q)}=f_q, \quad p_-^{(q)}=1-f_q,
\end{equation}
where $f_q=f(\alpha_S V_q^{\mathrm{loc}},T)$.
These probabilities describe the stationary distribution of the sensor for a given charge sector, rather than its time-dependent occupation during initialization.
Writing the sensor state as $\xi=\pm1$, the stationary mean is $\bar\xi_q=2f_q-1$.
The sensor-dependent Hamiltonian $H(t)=H_0(t)+(1+\xi(t))\delta H_{S1}/2$ can then be decomposed, for fixed $q$, into its mean and fluctuation:
\begin{equation}
    \begin{aligned}
    \overline H_q(t)
    &=
    H_0(t)+f_q\,\delta H_{S1},\\
    \delta H_q(t)
    &=
    \frac{\xi(t)-\bar\xi_q}{2}\,\delta H_{S1}.
    \end{aligned}
    \label{eq:app_occupation_mean_fluctuation}
\end{equation}
This decomposition is used only to interpret the effect of sensor fluctuations at a fixed charge sector.
The simulations instead evolve the sensor-conditioned density matrices with charge-dependent switching rates throughout initialization.
We evaluate $L_1$ using fixed projectors in the reference valley basis associated with $H_0=H_-$, assuming that sensor-induced basis rotations are perturbatively small.

\section{\label{app:phonon_rates}Phonon-assisted transition rates}

In this appendix, we calculate the acoustic-phonon transition rates using a deformation-potential model and a Gaussian envelope approximation.
We use the material parameters $\rho_{\mathrm{Si}}=2330~\mathrm{kg/m^3}$, $c_l=9330~\mathrm{m/s}$, $c_t=5420~\mathrm{m/s}$, $\Xi_d=5~\mathrm{eV}$, and $\Xi_u=8.77~\mathrm{eV}$~\cite{Yang2013, TahanJoynt2014}.
Here $\rho_{\mathrm{Si}}$ is the silicon mass density, $c_l$ and $c_t$ are the longitudinal and transverse sound velocities, and $\Xi_d$ and $\Xi_u$ are the dilatational and uniaxial deformation potentials.

For sensor configuration $s\in\{-,+\}$ and $E_{n,s}>E_{m,s}$, let $\hbar\omega_{nm}^{(s)}=E_{n,s}-E_{m,s}$ and
\begin{equation}
    \mathbf q_{l,t}=\frac{\omega_{nm}^{(s)}}{c_{l,t}}
    (\sin\theta\cos\phi,\sin\theta\sin\phi,\cos\theta).
\end{equation}
The subscripts $l$ and $t$ denote longitudinal and transverse acoustic modes, respectively, and $\theta$ and $\phi$ are the polar and azimuthal angles of the phonon wave vector.
The zero-temperature relaxation rate is $\Gamma_{nm}^{(0,s)}=\Gamma_{nm}^{l,(s)}+\Gamma_{nm}^{t,(s)}$, where
\begin{equation}
    \Gamma_{nm}^{l,(s)}
    =
    \frac{[\omega_{nm}^{(s)}]^3}{8\pi^2\rho_{\mathrm{Si}}\hbar c_l^5}
    \int\mathrm{d}\Omega \,
    (\Xi_d+\Xi_u\cos^2\theta)^2
    |M_{mn}^{(s)}(\mathbf q_l,t)|^2,
    \label{eq:gamma_l_main}
\end{equation}
\begin{equation}
    \Gamma_{nm}^{t,(s)}
    =
    \frac{[\omega_{nm}^{(s)}]^3}{8\pi^2\rho_{\mathrm{Si}}\hbar c_t^5}
    \int\mathrm{d}\Omega\,
    \Xi_u^2\cos^2\theta\sin^2\theta
    |M_{mn}^{(s)}(\mathbf q_t,t)|^2.
    \label{eq:gamma_t_main}
\end{equation}
We evaluate the angular integrals numerically with $\mathrm{d}\Omega=\sin\theta\,\mathrm{d}\theta\,\mathrm{d}\phi$.
Finite-temperature factors are given in Eq.~\eqref{eq:finite_temperature_rates_main}.

The effective electronic matrix element used in the rate calculation is
\begin{equation}
    M_{mn}^{(s)}(\mathbf q,t)
    =
    \langle m_s(t)|
    e^{i\mathbf q\cdot\mathbf r}
    |n_s(t)\rangle.
    \label{eq:phonon_matrix_element_main}
\end{equation}
Expanding $|n_s(t)\rangle$ in the localized basis of Eq.~\eqref{eq:singlet_basis_model} as $|n_s(t)\rangle=\sum_\lambda u_{\lambda n}^{(s)}(t)|\lambda\rangle$, with expansion coefficients $u_{\lambda n}^{(s)}(t)$, gives
\begin{equation}
    M_{mn}^{(s)}
    =
    \sum_{\lambda,\lambda'}
    u_{\lambda m}^{(s)*}
    u_{\lambda'n}^{(s)}
    \langle\lambda|
    e^{i\mathbf q\cdot\mathbf r}
    |\lambda'\rangle,
    \label{eq:app_M_expansion}
\end{equation}
with time arguments suppressed for compactness.
We use a Gaussian envelope centered at each dot,
\begin{equation}
    \psi_{\mathrm{env}}(\mathbf r)=
    \frac{1}{\pi^{3/4}a_\parallel\sqrt{a_z}}
    \exp\left(-\frac{x^2+y^2}{2a_\parallel^2}-\frac{z^2}{2a_z^2}\right),
\end{equation}
with lateral confinement length $a_\parallel=20~\mathrm{nm}$ and vertical confinement length $a_z=2~\mathrm{nm}$.
The corresponding density form factor is
\begin{equation}
    F(\mathbf{q}):=
    \int \mathrm{d}^3\mathbf{r}\,
    |\psi_{\mathrm{env}}(\mathbf r)|^2
    e^{i\mathbf q\cdot\mathbf r}
    =
    \exp\left[
    -\frac{1}{4}
    \left(a_\parallel^2q_\parallel^2+a_z^2q_z^2\right)
    \right],
    \label{eq:phonon_envelope_overlap}
\end{equation}
where $q_\parallel^2=q_x^2+q_y^2$.
Including the dot positions, the form factor of dot $Q_j$ is
\begin{equation}
    F_j(\mathbf q)=F(\mathbf q)e^{i\mathbf q\cdot\mathbf R_j},
    \label{eq:phonon_dot_form_factor}
\end{equation}
where $j=1,2$ and $\mathbf R_j$ is the center of $Q_j$.
The dot centers are separated along the $x$ direction, with
$\mathbf R_2-\mathbf R_1=(90,0,0)~\mathrm{nm}$.
The diagonal matrix elements in the localized basis are
\begin{equation}
    \begin{aligned}
    \langle S_0|e^{i\mathbf q\cdot\mathbf r}|S_0\rangle
    &=F_1(\mathbf q),\\
    \langle S_{\mu\nu}|e^{i\mathbf q\cdot\mathbf r}|S_{\mu\nu}\rangle
    &=F_2(\mathbf q),
    \end{aligned}
    \label{eq:phonon_diagonal_elements}
\end{equation}
with $\mu,\nu\in\{g,e\}$.

For off-diagonal matrix elements connecting states that differ only in the local valley state of one dot, we use the phenomenological approximation
\begin{equation}
    \langle\lambda|e^{i\mathbf q\cdot\mathbf r}|\lambda'\rangle
    \simeq
    i\mathbf q\cdot\mathbf d_{\lambda\lambda'}
    F(\mathbf{q})
    \label{eq:phonon_dipole_element}
\end{equation}
where $\mathbf d_{\lambda\lambda'}$ denotes the effective intervalley dipole matrix element.
Its Cartesian components $(x_v,y_v,z_v)$ are specified in Appendix~\ref{app:numerical_parameters}.
Other off-diagonal dipole elements are omitted.

\section{\label{app:numerical_parameters}Numerical parameters used in the model figures}

In this appendix, we summarize the model parameters used for the simulations and the sensor-voltage fit.
The common values are listed in Table~\ref{tab:model_parameters}.
\begin{table}[t]
\caption{Default model parameters. The fitted switching rate for Fig.~\ref{fig:sensor_voltage}(b,c) is specified in the text.}
\label{tab:model_parameters}
\begin{ruledtabular}
\begin{tabular}{lc}
Parameter & Value \\
\colrule
$E_{v1}$ & $200~\text{\textmu}\mathrm{eV}$ \\
$E_{v2}$ & $300~\text{\textmu}\mathrm{eV}$ \\
$t_c$ & $5~\text{\textmu}\mathrm{eV}$ \\
$\mathbf R_2-\mathbf R_1$ & $(90,0,0)~\mathrm{nm}$ \\
$T$ & $0.1~\mathrm{K}$ \\
$\alpha_S$ & $13.06~\text{\textmu}\mathrm{eV}/\mathrm{mV}$ \\
Adjacent sensor Coulomb-peak spacing & $10~\mathrm{mV}$ \\
$V_{\mathrm{ro}}-V_{\mathrm{peak}}$ & $1.3~\mathrm{mV}$ \\
$\Delta V$ & $1.0~\mathrm{mV}$ \\
$\Gamma$ & $1~\mathrm{GHz}$ \\
$\varepsilon_{\mathrm{ro}}$ & $-400~\text{\textmu}\mathrm{eV}$ \\
$\varepsilon_{\mathrm{M}}$ & $+3600~\text{\textmu}\mathrm{eV}$ \\
$t_{\mathrm{wait}}$ & $100~\text{\textmu}\mathrm{s}$ \\
\end{tabular}
\end{ruledtabular}
\end{table}

The phonon constants and envelopes are given in Appendix~\ref{app:phonon_rates}. The default total sensor switching rate is $\Gamma=1~\mathrm{GHz}$, whereas Figs.~\ref{fig:sensor_voltage}(b,c) use the fitted value $\Gamma=2.69217~\mathrm{GHz}$.

For local intervalley transitions in either dot, we use the dipole components $x_v=0.1~\mathrm{nm}$ and $y_v=z_v=0$ in Eq.~\eqref{eq:phonon_dipole_element}.
These values set an illustrative, uncalibrated transition-rate scale.
The sensor perturbation acts on $Q_1$ only, with $\delta\Delta_2=0$, and its phase is parameterized by
\begin{equation}
    \delta E_{v1}=2|\delta\Delta_1|\cos\theta_1,
    \quad
    \delta v_1=|\delta\Delta_1|\sin\theta_1.
    \label{eq:perturbation_polar_coordinates}
\end{equation}
Here $\theta_1$ is the phase of $\delta\Delta_1$ relative to the local valley phase $\phi_1$.
The behavior measure in Fig.~\ref{fig:simulation_regimes}(a) is evaluated using 16 uniformly spaced $\theta_1$ values, as described in Appendix~\ref{app:behavior_measure}.
The traces in Fig.~\ref{fig:simulation_regimes}(b) use $\theta_1=\pi/4$, $|\delta\Delta_1|=0.1$ and $1.0~\text{\textmu}\mathrm{eV}$, and $\Delta\phi_v=0.05\pi$, $0.12\pi$, and $0.9\pi$.
For both panels of Fig.~\ref{fig:simulation_regimes},
the sensor voltage is fixed at $V_{S1}=V_{\mathrm{ro}}$
throughout the ramp and subsequent wait, with
$V_{\mathrm{ro}}-V_{\mathrm{peak}}=1.3~\mathrm{mV}$.
Figures~\ref{fig:sensor_voltage}(a,b) also use $\theta_1=\pi/4$; panel (a) varies $|\delta\Delta_1|$ at $V_{S1}=V_{\mathrm{peak}}$, and panel (b) varies $V_{S1}$ and $\Delta\phi_v$ at $t_{\mathrm{ramp}}=200~\mathrm{ns}$ and $|\delta\Delta_1|=2~\text{\textmu}\mathrm{eV}$ (so $\delta E_{v1}/2=\delta v_1=\sqrt2~\text{\textmu}\mathrm{eV}$).

The model line cut used in Fig.~\ref{fig:sensor_voltage}(c) has $\Delta\phi_v/\pi=0.114531$ and $\Gamma=2.69217~\mathrm{GHz}$.
The fitting range for $\Gamma$ was restricted to values for which thermal broadening dominates over lifetime broadening in the charge sensor.
Denoting the calculated line cut by $g$, the overlay uses $y(x)=a\,g(x-x_0)+b$, where $x$ is the experimental sensor voltage, $x_0=417.65626~\mathrm{mV}$, $a=1.05771$, and $b=0.0$.
The horizontal shift, vertical scale, and baseline were fitted to the same voltage sweep used to choose $\Delta\phi_v$ and $\Gamma$.
The model line cut $g$ uses $V_{S1}-V_{\mathrm{peak}}$ in mV.
The $10~\mathrm{mV}$ Coulomb-peak spacing is based on the measured sensor response, while the sensor lever arm and switching rate are treated as effective model parameters.
The comparison reproduces the qualitative sensor-voltage dependence but does not uniquely determine the microscopic sensor parameters.

\section{\label{app:reduced_lz_noise}Population-only diagnostics for Fig.~\ref{fig:simulation_regimes}(b)}

In this appendix, we describe two reduced population diagnostics used to interpret the curves in Fig.~\ref{fig:simulation_regimes}(b).
Both use the same five singlet states, initialization sequence, and final conditional $L_1$ as the full model.
They separate coherent Landau--Zener branching from sensor-conditioned population kinetics, rather than providing independent experimental fits.

\subsection{Landau--Zener diagnostic}

In this diagnostic, we omit the sensor terms and approximate the ramp by ordered, independent Landau--Zener crossings between $|S_0\rangle$ and the four separated valley branches of $H_0(t)$~\cite{Shevchenko2010, Cywinski2026}.
For ramp rate
$v=|\varepsilon_{\mathrm M}-\varepsilon_{\mathrm{ro}}|/t_{\mathrm{ramp}}$,
the diabatic survival probability at crossing $j$ is
\begin{equation}
	p_j^{\mathrm{LZ}}
	=
	\exp\left[
	-\frac{2\pi |g_j|^2}{\hbar v}
	\right].
	\label{eq:app_lz_probability}
\end{equation}
Here $|g_j|=\sqrt2|t_{\mathrm{inter}}|$ or $\sqrt2|t_{\mathrm{intra}}|$ according to Eq.~\eqref{eq:five_level_hamiltonian_model}, and the transfer probability is $1-p_j^{\mathrm{LZ}}$.
After propagating populations through the crossings, we evolve them during $t_{\mathrm{wait}}$ using phonon transitions between eigenstates of $H_0(\varepsilon_{\mathrm M})$, with the rates in Appendix~\ref{app:phonon_rates}.
Thus the dotted curves include Landau--Zener branching during the ramp and thermal phonon transitions during the wait, but no sensor-induced fluctuations.

\subsection{\label{app:sensor_conditioned_noise}Sensor-conditioned valley-noise diagnostic}

For the dashed curves in Fig.~\ref{fig:simulation_regimes}(b), we retain the two sensor configurations and evolve populations in their instantaneous conditional eigenbases $H_s(t)|n,s;t\rangle=E_{n,s}(t)|n,s;t\rangle$.
The Hamiltonians are those of Eq.~\eqref{eq:Hs_model}, with $\delta\Delta_2=0$, and the switching rates depend on the double-dot charge sector.
The resulting probability vector has ten components,
\begin{equation}
    \mathbf{P}(t)
    =
    \bigl(p_{1,+},\ldots,p_{5,+},
    p_{1,-},\ldots,p_{5,-}\bigr)^{T},
    \label{eq:app_noise_10d_vector}
\end{equation}
where $p_{n,s}$ denotes the joint population of the sensor state $s$ and the $n$-th instantaneous eigenstate.

Sensor switching transfers populations between conditional eigenbases. The five-state factors $\sqrt{W_{\mp\to\pm}}$ of the joint-space operators in Eq.~\eqref{eq:joint_sensor_jumps} give the transition rates
\begin{equation}
    \Gamma^{\mathrm{S1}}_{m,\mp\to n,\pm}(t)
    =\left|\langle n,\pm;t|\sqrt{W_{\mp\to\pm}}|m,\mp;t\rangle\right|^2.
    \label{eq:app_noise_sensor_transition_rate}
\end{equation}
These switching rates distinguish the $(4,0)$ and $(3,1)$ charge sectors but do not resolve valley branches within a sector.

The same finite-temperature phonon bath used in the full calculation is included independently within each sensor sector.
Denoting the phonon transition rates in sensor sector $\pm$ by $\Gamma^{\mathrm{ph},\pm}_{m\to n}(t)$, the populations obey
\begin{equation}
\begin{aligned}
    \dot p_{n,\pm}
    ={}&
    \sum_{m\neq n}
    \left[
    \Gamma^{\mathrm{ph},\pm}_{m\to n}p_{m,\pm}
    -\Gamma^{\mathrm{ph},\pm}_{n\to m}p_{n,\pm}
    \right]\\
    &+\sum_m
    \left[
    \Gamma^{\mathrm{S1}}_{m,\mp\to n,\pm}p_{m,\mp}
    -\Gamma^{\mathrm{S1}}_{n,\pm\to m,\mp}p_{n,\pm}
    \right].
    \label{eq:app_noise_population_equation}
\end{aligned}
\end{equation}
Equation~\eqref{eq:app_noise_population_equation} defines a time-dependent $10\times10$ Markov generator, with phonon transitions within each sensor sector and switching between sectors.

The initial qubit state is $|S_0\rangle$, with the sensor initialized according to the stationary probabilities $p_s^{(4,0)}$ defined in Appendix~\ref{app:sensor_stationary_interpretation}.
The initial populations in the conditional eigenbases are therefore
\begin{equation}
    p_{n,s}(0)= p_s^{(4,0)} |\langle n,s;0|S_0\rangle|^2.
    \label{eq:app_noise_initial_population}
\end{equation}

We propagate the population equation through the ramp with a midpoint matrix exponential using at least 2000 steps and a maximum target step of $1~\mathrm{ns}$, followed by a time-independent generator during the wait.
At the final time, the population of each reference-basis state $|S_\alpha\rangle$ is
\begin{equation}
    p_{\alpha}(t_f)
    =
    \sum_{s=\pm}\sum_{n=1}^{5}
    \left|
    \langle S_{\alpha}|n,s;t_f\rangle
    \right|^2
    p_{n,s}(t_f),
    \label{eq:app_noise_lab_population}
\end{equation}
where $\alpha\in\{0,eg,gg,ee,ge\}$ labels the states in Eq.~\eqref{eq:singlet_basis_model}.
We then evaluate $L_1$ from the resulting $(3,1)$ populations using Eq.~\eqref{eq:dot_resolved_leakage_model}.

This diagnostic retains sensor-state and population correlations but discards conditional coherences and explicit instantaneous-basis-motion terms.
It therefore omits coherent Landau--Zener transitions and St\"uckelberg interference, coherence transfer at sensor jumps, and nonsecular phonon effects.
It is a population diagnostic, not an exact reduction of the full density-matrix dynamics.

\section{\label{app:behavior_measure}Behavior measure}

In this appendix, we specify the sampling grids and threshold convention used to evaluate Eq.~\eqref{eq:behavior_measure_main}.
At fixed $\Delta\phi_v$ and $|\delta\Delta_1|$, we sample $N_t=11$ uniformly spaced ramp times between $0.1$ and $4~\text{\textmu}\mathrm{s}$.
We also sample $N_\theta=16$ uniformly spaced perturbation phases $\theta_1$ over one full $2\pi$ period, including $0$ but excluding $2\pi$ to avoid double-counting.
For each phase, the changes between adjacent ramp-time points are evaluated as defined in Sec.~\ref{subsubsec:behavior_measure}.

We assign each change a thresholded sign,
\begin{equation}
    \operatorname{sgn}_{\epsilon}(x)=
    \begin{cases}
    +1,&x\geq\epsilon,\\
    0,&|x|<\epsilon,\\
    -1,&x\leq-\epsilon,
    \end{cases}
    \quad\epsilon=0.005.
    \label{eq:app_thresholded_sign}
\end{equation}
The threshold assigns zero to changes with an absolute magnitude below $0.005$ in the calculated leakage population.
Its purpose is to avoid classifying small numerical variations as increasing or decreasing trends.
The behavior measure defined in Eq.~\eqref{eq:behavior_measure_main} is
\begin{equation}
    \mathcal{M}=\frac{1}{N_\theta(N_t-1)}\sum_{j=1}^{N_\theta}\sum_{m=1}^{N_t-1}\operatorname{sgn}_{\epsilon}\!\left[\Delta L_{1,m}(\theta_{1,j})\right],
    \label{eq:app_behavior_measure_explicit}
\end{equation}
where $\theta_{1,j}$ is the $j$th sampled perturbation phase.

Subthreshold changes contribute zero but remain in the average.
Accordingly, $\mathcal M=\pm1$ requires every sampled change to have a magnitude of at least $\epsilon$ and the same sign.
Intermediate values can also result from weak changes or differing trends across phases and do not, by themselves, establish nonmonotonicity.
The measure characterizes trend direction, not the size of the population change.

\bibliography{reference_submit}
\end{document}